\documentclass[a4paper,11pt]{article}
\pdfoutput=1 

\usepackage{jheppub} 

\usepackage[T1]{fontenc} 

\usepackage[svgnames]{xcolor}
\usepackage{parskip}
\usepackage{breqn}
\allowdisplaybreaks
\usepackage{slashed}
\usepackage{bm}
\usepackage{comment}
\usepackage{longtable}

\newcommand{\nn}{\nonumber}
\renewcommand{\t}{\tilde}
\newcommand{\h}{\hat}
\newcommand{\fnsep}{\textsuperscript{,}}

\preprint{USTC-ICTS/PCFT-26-103}

\title{\boldmath Shockwaves in type IIB warped compactifications and graviton mediated amplitudes}

\author[a]{Naman Agarwal,}
\author[b,c]{Ratul Mahanta}

\affiliation[a]{Department of Physics \& Astronomy, \\
University of Manitoba, Winnipeg, Manitoba R3T 2N2, Canada}
\affiliation[b]{Interdisciplinary Center for Theoretical Study, University of Science and Technology of China, Hefei, Anhui 230026, China}
\affiliation[c]{Peng Huanwu Center for Fundamental Theory, Hefei, Anhui 230026, China}

\emailAdd{agarwaln@myumanitoba.ca}
\emailAdd{ratul.mahanta@ustc.edu.cn}

\abstract{We construct exact gravitational shockwave solutions in warped type IIB flux compactifications on Calabi-Yau orientifolds. We identify shockwave sources arising from within type IIB string theory itself, namely, null gauge field configurations on spacefilling D3-branes, apart from the conventional massless point particle source. The former construction is achieved by arranging these gauge field configurations in pairs of opposite signs. Using the time delay experienced by a massless probe crossing the shockwave, we extract the corresponding tree-level graviton mediated scattering amplitudes in the high energy, small angle regime, incorporating the entire tower of Kaluza-Klein graviton exchanges. The effects of warping and fluxes enter through the 4D Newton constant and the masses and internal wavefunctions of the Kaluza-Klein gravitons. We also discuss the scope for additional shockwave sources involving unstabilized moduli and the implications of our results for the classical Regge growth conjecture.}

\begin{document} 
\maketitle
\flushbottom

\section{Introduction}

Warped flux compactifications of type IIB string theory \cite{Dasgupta:1999ss,Greene:2000gh,Giddings:2001yu} have found numerous phenomenological applications, including hierarchy generation, moduli stabilization, inflation and particle physics model building (for recent reviews, see \cite{Cicoli:2023opf,Marchesano:2024gul}). The framework of warped flux compactifications also emerged from studies of M-theory \cite{Becker:1996gj,Becker:2001pm} and F-theory \cite{Dasgupta:1999ss,Greene:2000gh}. The type IIB constructions feature an imaginary self-duality (ISD) condition on the complex three-form flux $G_3$ (hereafter referred to as ISD flux compactifications). In these compactifications, the warping of the 10D geometry is supported by quantized three-form fluxes together with local sources such as D-branes and negative tension orientifold planes. Apart from their phenomenological relevance, warped string compactifications are also of interest in studies of the consistency and high energy behaviour of gravitational scattering amplitudes \cite{Chowdhury:2019kaq}. In particular, in connection with the classical Regge growth conjecture \cite{Chowdhury:2019kaq,Chandorkar:2021viw}, it has been suggested to study graviton scattering in warped string compactifications where the dilaton is a modulus \cite{Strings2024:OpenQuestions,Strings2026:ConcludingRemarks}.\footnote{See the questions raised by S. Minwalla.} However, since a conventional worldsheet CFT description of these compactifications is not yet known, a direct computation of scattering amplitudes using worldsheet techniques is not presently available.

On the other hand, gravitational shockwave backgrounds constitute an important class of exact solutions of Einstein's equations, originally studied in \cite{Aichelburg:1970dh,Dray:1984ha} and subsequently generalized to curved spacetimes with nontrivial matter fields \cite{Sfetsos:1994xa}. Such solutions have also been constructed in higher dimensional gravitational theories, including braneworld scenarios \cite{Emparan:2001ce,Kaloper:2005wa} and warped flux compactifications of 6D supergravity \cite{Tolley:2007et}. In these constructions, the shockwaves are typically supported by introducing an additional source describing a massless point particle. Apart from their interest as exact solutions, gravitational shockwave backgrounds provide a useful tool for computing graviton mediated scattering amplitudes in the high energy, small angle regime. This relies on the relation between the time delays experienced by probes crossing the shockwave and the corresponding scattering amplitudes in the eikonal approximation \cite{tHooft:1987vrq,Kabat:1992tb,Camanho:2014apa}. This approach to computing scattering amplitudes has also been applied to higher dimensional and warped gravitational backgrounds. In particular, \cite{Emparan:2001ce} studied exact shockwaves and Planckian scattering in Randall-Sundrum and ADD scenarios, including the contributions of Kaluza-Klein modes, while \cite{Nastase:2004pc} investigated shockwave solutions and high energy scattering in general gravitational backgrounds. More recently, \cite{KoemansCollado:2019lnh} studied eikonal scalar scattering in 5D gravity compactified on a circle and established its correspondence with shockwave time delays.

In this work, we aim to construct exact gravitational shockwave solutions in warped compactifications of type IIB string theory in the presence of nontrivial fluxes, and to identify sources for such geometries arising from within type IIB string theory itself.\footnote{unlike the pp-wave solutions within type IIB supergravity compactifications in which the wave profiles are sourced directly by R--R or NS--NS field strengths \cite{Blau:2001ne,Russo:2002rq,Michelson:2002wa,Maldacena:2002fy,Russo:2002qj,Sadri:2003ib}, with flux configurations that cannot by themselves support the warping considered here. Our motivation stems from the need to examine more rigorously the consistency of 4D effective field theories arising from warped type IIB compactifications, given their widespread use in phenomenology.} We then use these shockwave backgrounds to compute graviton mediated scattering amplitudes following the prescription of \cite{Kabat:1992tb,Camanho:2014apa}. The scope of our analysis is as follows:
\begin{itemize}
  \item \textbf{Shockwave constructions:} We work at the level of the two derivative type IIB theory, extending arbitrary Giddings-Kachru-Polchinski (GKP) compactifications \cite{Giddings:2001yu} on Calabi-Yau orientifolds with constant axiodilaton, imaginary self-dual 3-form fluxes, self-dual 5-form flux and D3/O3 local sources. Apart from the conventional massless point particle source, we identify configurations of worldvolume gauge fields on spacefilling D3-branes that support gravitational shockwaves without requiring modifications to the background flux configuration. We determine the corresponding shockwave profiles, allowing for nontrivial dependence on the internal coordinates, and study their asymptotic behaviour.
  
  \item \textbf{Scattering amplitudes:} By studying the propagation of massless probes across these shockwave backgrounds, we extract the tree-level graviton mediated scattering amplitudes in the high energy, small angle regime, accounting for the entire tower of Kaluza-Klein graviton exchanges. We also address the regularization of the D3-brane gauge field source profiles and the interpretation of the corresponding scattering kernels. Furthermore, we discuss how the couplings of scalar probes to gravity can affect the resulting scattering amplitudes.
  
  \item \textbf{Regge behaviour:} The above computations concern amplitudes in the Regge limit ($s\to\infty$ at fixed $t$). The $s^2$ dependence of the resulting nonvanishing scattering kernels is manifest and consistent with the classical Regge growth conjecture. Our analysis is, however, restricted to the two derivative theory and does not address the Regge behaviour of the full string amplitudes at finite $\alpha^\prime$. Moreover, we consider only the graviton mediated contributions rather than the complete tree-level amplitudes involving all possible exchanges and contact interactions.
\end{itemize}

The rest of the article is organized as follows. In section \ref{sec:IIBShockwaveSol}, we construct exact gravitational shockwave solutions in warped type IIB flux compactifications, identify their sources and study their asymptotic properties. In section \ref{sec:GravMedAmp}, we compute the corresponding graviton mediated scattering amplitudes. In section \ref{sec:Discussions}, we summarize our results and discuss several aspects of our work, including additional shockwave sources, scalar probe couplings and the classical Regge growth conjecture. Our conventions and the details of the underlying type IIB supergravity and D-brane systems are collected in the appendices.

\section{Shockwave solutions with type IIB fluxes}
\label{sec:IIBShockwaveSol}

In this section, we consider type IIB supergravity in the presence of local sources and construct warped 10D backgrounds in which the 4D sector describes a shockwave whose profile may depend on the internal coordinates, while the 6D internal manifold is a compact space with a conformal factor. Our focus is on type IIB ISD flux compactifications; in particular, we extend the GKP construction, whose formulation in terms of the 10D equations of motion makes the ISD condition explicit without relying on supersymmetry conditions, to accommodate shockwave geometries. In our constructions, the warp factor is supported by type IIB fluxes and D3-brane/O3-plane sources, while the shockwave profile is supported by additional sources detailed below. For notation and conventions used, see table~\ref{tab:Conven}.

\subsection{Generalities}
\label{sec:IIBShockwaveGen}

Here we present the general framework for our construction, which can be implemented by extending an arbitrary GKP Calabi-Yau orientifold compactification \cite{Giddings:2001yu}. At this stage, we derive the general equations that the shockwave profile must satisfy, and present a general solution keeping the source unspecified. For details of the underlying type IIB supergravity system and the D3/O3 local sources, see appendices~\ref{app:SUGRAEOMs} and~\ref{app:D3O3Loc}, respectively. In the subsequent subsection, we explore possible additional sources that can support the shockwave and determine the corresponding shockwave profiles.

Consider a 10D geometry of the form
\begin{align}
  ds_{10}^2=e^{2A(y)}\h g_{\mu\nu}(x,y)dx^\mu dx^\nu+e^{-2A(y)}\t g_{mn}(y)dy^mdy^n\,, \label{eq:10Dwarpedgeo}
\end{align}
where the 4D metric $\h g_{\mu\nu}$ takes the shockwave form\footnote{In terms of the 4D Cartesian coordinates $x^\mu\,,\, \mu=0,1,2,3$, the lightcone coordinates are chosen as $u=x^0-x^3\,,\, v=x^0+x^3$, while the transverse coordinates $x^1,x^2$ remain unchanged.}
\begin{align}
  \h g_{\mu\nu}(x,y)dx^\mu dx^\nu=-du dv+H(u,\mathbf{x}_\perp,y)du^2+\delta_{ij}dx^idx^j\,,\quad H(u,\mathbf{x}_\perp,y)=\delta(u)h(\mathbf{x}_\perp,y)\,,
\end{align}
where $\mathbf{x}_\perp=(x^1,x^2)$ denotes the two spatial coordinates transverse to the $(u,v)$ plane. This is the standard impulsive shockwave metric ansatz \cite{Aichelburg:1970dh,Camanho:2014apa}, with the additional allowance for the dependence of the shockwave profile on the internal coordinates as considered in higher dimensional gravitational backgrounds, e.g., in \cite{Nastase:2004pc,Emparan:2001ce,KoemansCollado:2019lnh}.

We consider a Ricci-flat internal manifold, i.e. $\t R_{mn}=0$, together with the type IIB flux configuration considered in GKP \cite{Giddings:2001yu}:\footnote{The imaginary self-duality and closedness of $G_3$ imply its harmonicity w.r.t. $\t g_{mn}$.}
\begin{align}
  \t F_5=\h\epsilon\wedge\t de^{4A(y)}+\t\star\t de^{-4A(y)}\,,\quad \t\star G_3=iG_3\,,\quad \t dG_3=0\,,\quad \tau=\textrm{constant}\,. \label{eq:GKPFluxesTau}
\end{align}
A difference from GKP is that, here, $\h\epsilon$ denotes the Levi-Civita volume form associated with the shockwave metric $\h g_{\mu\nu}$. Below, we argue that these flux choices solve the type IIB flux equations of motion and support the warp factor $A(y)$. We then determine the additional ingredient required to support the shockwave profile $H$.

Although $\h g_{\mu\nu}$ depends on $y$ through $H$, its determinant does not ($\h g=-1/4$), and hence $\h\epsilon$ is independent of $H$, i.e. $\t d\h\epsilon=0$. Consequently, the flux and axiodilaton equations \eqref{eq:FluxTauLocal} are satisfied by the same mechanism as in the GKP construction, as internal derivatives do not generate any additional terms arising from the $y$-dependence of the shockwave profile. In particular, as follows from the $\t F_5$ Bianchi identity, the warp factor $A(y)$ is governed by the GKP Poisson equation:
\begin{align}
  \t d\t\star\t d e^{-4A}=\frac{i}{2}\frac{G_3\wedge\bar G_3}{\textrm{Im}\tau}+2\kappa_{10}^2\t\epsilon\, \sum_rQ_3^r\frac{\delta^6(y^m-y_{{\rm br},r}^m)}{\sqrt{\t g(y)}}\,. \label{eq:WarpPoisson}
\end{align}
Integrating the above equation over the closed internal manifold yields the usual GKP D3-brane tadpole cancellation condition, requiring negative D3 charge supplied by O3-planes. Accordingly, the Ricci-flat internal manifold may be taken to be a Calabi-Yau orientifold.

Now let us turn to the Einstein field equations \eqref{eq:EinsteinFieldLocal}. For the 10D geometry \eqref{eq:10Dwarpedgeo}, the components of the Einstein tensor are:
\begin{align}
  &G_{\mu\nu}= \h G_{\mu\nu} -\frac{1}{2}e^{4A}\delta(u)\t\nabla^{\t 2}h\delta^u_\mu\delta^u_\nu -2\h g_{\mu\nu}e^{4A}\left(\t\nabla^{\t 2}A-2\partial_mA\partial^{\t m}A\right)-\frac{1}{2}\h g_{\mu\nu}e^{4A}\t R\,, \nn\\
  &G_{mn}=\t G_{mn}-8\partial_mA\partial_nA+4\t g_{mn}\partial_lA\partial^{\t l}A -\frac{1}{2}\t g_{mn}e^{-4A}\h R\,, \nn\\
  &G_{\mu m}=0\,,
\end{align}
with\footnote{Clearly, unlike GKP, the 4D spacetime $\h g_{\mu\nu}$ considered here is non-Ricci flat.}
\begin{align}
  \h G_{\mu\nu}=-\frac{1}{2}\delta(u)\nabla_\perp^2 h\delta^u_\mu\delta^u_\nu\,,\quad \h R=0\,,\quad \t R=0\,.
\end{align}
The nonvanishing components of the energy-momentum tensors (\ref{eq:SUGRAEinsteinEq},\ref{eq:WarpedLocalNonTriv}) are:
\begin{align}
  &T^5_{\mu\nu}=-4\h g_{\mu\nu}e^{4A}\partial_lA\partial^{\t l}A\,,\quad T^5_{mn}=4\t g_{mn}\partial_lA\partial^{\t l}A-8\partial_mA\partial_nA\,, \nn\\
  &T^3_{\mu\nu}=-\frac{e^{8A}}{4\textrm{Im}\tau}\h g_{\mu\nu}G_3\cdot \bar{G}_3\,,\quad T^{\textrm{loc},r}_{\mu\nu}=-T_3^r\kappa_{10}^2 \h g_{\mu\nu} e^{8A} \frac{ \delta^{6}(y^m-y_{{\rm br},r}^m)}{\sqrt{\t g}}\,.
\end{align}
The $H$-dependence of these energy-momentum tensors enters only through the external metric $\h g_{\mu\nu}$; otherwise, the structure is the same as in GKP construction.

Using the warp factor equation \eqref{eq:WarpPoisson} together with $Q_3^r=T_3^r$ for each D3-brane/O3-plane \eqref{eq:D3O3charges}, the part of the $\mu\nu$-Einstein equations proportional to $\h g_{\mu\nu}$ retains the same structure as in the GKP construction and cancels also for a nontrivial shockwave profile $h(\mathbf{x}_\perp,y)$. The full $mn$-equations are likewise satisfied. The remaining uncancelled piece appears in the $uu$-component of the Einstein tensor and is
\begin{align}
  -\frac{1}{2}\delta(u)\left[\nabla_\perp^2h+e^{4A}\t\nabla^{\t 2}h\right]\equiv G_{uu}^{\rm sw}\,,
\end{align}
which therefore requires an additional source contribution to $T_{uu}$.

We now discuss the general form of $T_{uu}^{\rm sw}$ required to support this contribution to $G_{uu}$ and determine the corresponding solution for $h$. In the subsequent subsection, we identify sources that generate such a $T_{uu}^{\rm sw}$ without affecting the remaining equations of motion. Choose a complete orthonormal set of real eigenfunctions ${\psi_k(y)}$ on the internal manifold satisfying\footnote{Weighted eigenfunction bases of this type have appeared in warped KK reductions in different contexts, including warped type IIB compactifications \cite{Shiu:2008ry}, dilaton--axion fluctuations in warped throats \cite{Frey:2006wv}, graviton KK modes in warped deformed conifolds \cite{Firouzjahi:2005qs}, and gravitational-wave KK spectra in warped compactifications \cite{Andriot:2019hay}.}
\begin{align}
  e^{4A}\t\nabla^{\t 2}\psi_k=-m_k^2\psi_k\,,\quad \int d^6y\sqrt{\t g} e^{-4A}\psi_k\psi_l=\delta_{kl}\,. \label{eq:OrthoNormEigen6D}
\end{align}
With this normalization, the corresponding completeness relation is
\begin{align}
  \sum_k\psi_k(y_1)\psi_k(y_2)=e^{4A(y_1)}\frac{\delta^6(y_1^m-y_2^m)}{\sqrt{\t g(y_1)}}\,. \label{eq:Eigen6DComplete}
\end{align}
Expanding the shockwave profile and its supporting energy-momentum tensor component in this basis,\footnote{Conventionally, a proportionality constant $P_u$ has been introduced, whose relation to the covariant lightcone momentum component of the shockwave source is given in section \ref{sec:GravMedAmp}.}\fnsep \footnote{The $\psi_k$ appearing in the shockwave expansion are the internal wavefunctions of 4D Kaluza-Klein (KK) gravitons with masses $m_k$ \cite{Shiu:2008ry}.}
\begin{align}
  h(\mathbf{x}_\perp,y)=\sum_k h_k(\mathbf{x}_\perp)\psi_k(y)\,,\quad T^{\rm sw}_{uu}=-P_u\delta(u)\sum_k\mathsf{T}_k(\mathbf{x}_\perp)\psi_k(y)\,,\quad P_u<0 \,,
\end{align}
the requirement $G_{uu}^{\rm sw}=T_{uu}^{\rm sw}$ reduces mode by mode to
\begin{align}
   \nabla_\perp^2h_k- m_k^2h_k=2P_u\mathsf{T}_k(\mathbf{x}_\perp)\,,\quad \forall k\,.
\end{align}
These are modified Helmholtz equations for $m_k\neq 0$, while the zero mode reduces to the Poisson equation, and their solutions can be obtained using a Fourier transform as follows.
\begin{align}
  &h_k(\mathbf{x}_\perp)=-\frac{2P_u}{(2\pi)^2}\int d^2\mathbf{q}_\perp\frac{\bar{\mathsf{T}}_k(\mathbf{q}_\perp) e^{i\langle \mathbf{q}_\perp, \mathbf{x}_\perp\rangle}}{(q_\perp^2+m_k^2)}\,,\quad \bar{\mathsf{T}}_k(\mathbf{q}_\perp)=\int d^2\mathbf{x}_\perp \mathsf{T}_k(\mathbf{x}_\perp)e^{-i\, \langle \mathbf{q}_\perp, \mathbf{x}_\perp\rangle}\,, \\
  &q_\perp^2=\delta_{ij}q^iq^j\,,\quad \langle \mathbf{q}_\perp, \mathbf{x}_\perp\rangle=\delta_{ij}q^ix^j\,, \nn
\end{align}
up to homogeneous solutions fixed by boundary conditions, such as those imposed on the behaviour of the shockwave profile at transverse infinity. We discuss this behaviour of the shockwave profiles for specific sources in section \ref{sec:4DAsympFlat}.

We close this subsection by noting a few properties of the weighted eigenvalue problem employed above. Its spectrum is non-negative:
\begin{align}
  m_k^2=\frac{\int d^6y\sqrt{\t g}\,\t\nabla^{\t n}\psi_k\t\nabla_n\psi_k}{\int d^6y\sqrt{\t g}\,e^{-4A}\psi_k^2}\geq 0\,,
\end{align}
where we have used that the internal manifold is without boundary.\footnote{The internal manifold is a CY orientifold for us. Equivalently, one can lift the eigenvalue problem to the covering CY manifold. In that case, the orientifold even eigen functions $\psi_k$ are of interests.} Thus, for the zero mode $m_0^2=0$, one has
$\t\nabla_n\psi_0=0$, so that $\psi_0$ is constant. The orthonormality condition then fixes this constant in terms of the warped internal volume:
\begin{align}
  \psi_0=\frac{1}{\sqrt{V_{\rm w}}}\,,\quad V_{\rm w}=\int d^6y\,\sqrt{\t g}\,e^{-4A}\,.
\end{align}
As a consequence all massive modes have zero warped average.

\subsection{Shockwave sources and profiles}
\label{sec:SWSourceProfile}

Here we identify several possible sources that can generate the required $T_{uu}^{\rm sw}$. Such a source must satisfy two criteria: the resulting contribution to $T_{uu}$ should have the required $\delta(u)$ dependence, and the source should not induce nontrivial modifications to the remaining Einstein and form equations.

\subsubsection{D3-brane gauge fields}

Here we consider gauge field(s) living on spacefilling D3-brane(s). For details of the system, see appendix~\ref{app:DpGaugeField}. For the flux configuration \eqref{eq:GKPFluxesTau} considered here, $B_2$ and $H_3$ are purely internal, and hence their pullbacks to a spacefilling D3-brane vanish.\footnote{See appendix~\ref{app:D3GaugeFieldSpacefill} for our choice of brane embedding.} Moreover, the axiodilaton is constant. Consequently, the equation of motion and Bianchi identity for the gauge field reduce to
\begin{align}
  \h d\h\star F_2=0\,,\qquad \h dF_2=0\,, \label{eq:D3GaugeFieldMaxwell}
\end{align}
where $F_2(x)$ denotes the field strength. These are the source-free Maxwell equations on the 4D shockwave geometry $\h g_{\mu\nu}$.

The requirement that the energy-momentum tensor \eqref{eq:D3GaugeFieldSpacefillEMTen} have only a nonvanishing $uu$-component excludes $du\wedge dv$ and $dx^1\wedge dx^2$ components of $F_2$, even though such components with constant coefficients are allowed by the above equations.

Here, we report two simple classes of solutions to the above equations whose contributions to $T_{uu}$ exhibit the important feature that the $u$-dependence factorizes, namely:
\begin{align}
  &F_2^I=E(u)\, du\wedge d_\perp f(\mathbf{x}_\perp)\,,\quad \nabla_\perp^2 f=0\,, \nn \\
  &F_2^{II}=E_1(u)du\wedge dx^1+E_2(u)du\wedge dx^2\,, \label{eq:D3GaugeFieldSol}
\end{align}
both of which contribute only to the $uu$-component of the energy-momentum tensor, respectively given by
\begin{align}
  &T_{uu}^I=-P_uE^2(u)\, \delta^{ij}\frac{\partial f}{\partial x^i}\frac{\partial f}{\partial x^j}\, \psi(y)\,,\quad T_{uu}^{II}=-P_u\left[E_1^2(u)+E_2^2(u)\right]\psi(y)\,, \nn\\
  &\psi(y)=e^{4A(y)}\frac{\delta^6(y^m-y^m_{\rm br})}{\sqrt{\t g(y)}}\,,\quad P_u=-(2\pi\alpha^\prime)^2T_3\kappa_{10}^2e^{-\Phi}\,. \label{eq:D3GaugeFieldT-I-II}
\end{align}
Additionally, they satisfy
\begin{align}
  F_2\cdot F_2=0\,,\quad F_2\wedge F_2=0\,, \label{eq:NullD3GaugeField}
\end{align}
and hence describe null electromagnetic fields.\footnote{Null electromagnetic plane wave solutions with arbitrary profiles have been considered in the context of 4D general relativity in \cite{NORDTVEDT1962426}.}

The D3-brane gauge field also contributes to the dilaton and $B_2$ equations of motion; see appendix~\ref{app:DpGaugeField}. The former contribution is proportional to $F_2\cdot F_2$ and therefore vanishes for the solutions considered above. The latter is linear in $F_2$ and can be canceled by considering two coincident D3-branes carrying opposite field strengths, $F_2$ and $-F_2$.\footnote{Equivalently, in the nonabelian gauge theory description of coincident D-branes \cite{Myers:1999ps,Myers:2003bw}, this configuration can be realized as a traceless diagonal matrix-valued gauge field strength $\mathbf F_2=\textrm{diag}(F_2,-F_2)$ on a stack of two coincident D3-branes.} Since the contribution to the energy-momentum tensor is quadratic in the field strength, the two contributions add rather than cancel. For the two-brane configuration, $P_u$ includes both contributions, doubling its single-brane value.

For our shockwave constructions, we require nontrivial gauge field contributions to the energy-momentum tensor, and accordingly we have computed the relevant contributions from the DBI action above. However, the Wess-Zumino action mentioned in \eqref{eq:D3O3charges} acquires additional terms in the presence of worldvolume gauge fields on D3-branes,\footnote{The D3-brane worldvolume WZ action reads \cite{Johnson:2000ch,Frey:2003tf,Hebecker:2023qwl}: $$S_{\textrm{WZ}}=Q_3\int_{\Sigma_4}\left[P[C]_4+\frac{1}{2}P[B]_2\wedge P[C]_2+P[C]_2\wedge\mathcal F_2+\frac{1}{2}P[C]_0\mathcal F_2\wedge\mathcal F_2\right]\,,\quad \mathcal F_2=2\pi\alpha^\prime F_2-P[B]_2\,.$$} which, being independent of the 10D spacetime metric, do not contribute to the energy-momentum tensor. Nevertheless, their contributions to the form equations and the worldvolume gauge field equations of motion also vanish for the configurations considered above, as we argue below. The additional contributions to the $B_2$ and $C_2$ equations of motion are linear in $F_2$ and hence cancel for our above arrangement of gauge field configurations on D3-branes in pairs of opposite signs.\footnote{In \eqref{eq:D3O3charges}, we have omitted the $B_2$- and $C_2$-dependent WZ couplings that are present even in the absence of worldvolume gauge fields. Their contributions to the form equations vanish since, for the flux configuration \eqref{eq:GKPFluxesTau} considered here, both $B_2$ and $C_2$ are purely internal, and hence $P[B]_2=P[C]_2=0$.} The gauge field contribution to the $C_0$ equation of motion is proportional to $F_2\wedge F_2$ and vanishes due to \eqref{eq:NullD3GaugeField}. Moreover, the gauge field contribution from the WZ action to its own equation of motion vanishes due to the Bianchi identity \eqref{eq:D3GaugeFieldMaxwell} and the constancy of $C_0$.

Having verified that the remaining equations of motion are satisfied, we may now regulate the field strength profiles by taking $E(u)=E_\epsilon(u)$ for the first class and $E_i(u)=E_\epsilon(u)/\sqrt{2}$ for the second class, where $E_\epsilon(u)$ is chosen such that
\begin{align}
  \int du\, E_\epsilon^2(u)=c\,,\quad \lim_{\epsilon\to 0}E_\epsilon^2(u)=c\delta(u)\,,\quad c>0\,,
\end{align}
with the latter limit understood in the distributional sense. For example,
\begin{align}
  E_\epsilon(u)=\frac{c^{1/2}}{(2\pi\epsilon)^{1/4}}e^{-\frac{u^2}{4\epsilon}}\,.
\end{align}
In the $\epsilon\to0$ limit, both classes therefore generate a $T_{uu}$ proportional to $\delta(u)$, as required to support the shockwave profile.\footnote{The emergence of a delta function profile in the energy-momentum tensor of electromagnetic fields in an appropriate limit has also been studied in the context of 4D general relativity in \cite{Lousto:1988ua,Steinbauer:1996fv,Steinbauer:2006qi}.}

\paragraph{\underline{Shockwave profiles:}} For both classes of field strengths considered above, the $\mathbf{x}_\perp$- and $y$-dependences of $T_{uu}^{\rm sw}$ factorize, and in the shockwave limit we obtain\footnote{Here we have set $c=1$; a different choice can be absorbed into $P_u$.}\fnsep \footnote{More generally, \eqref{eq:D3GaugeFieldSpacefillEMTen} implies the same internal dependence for any spacefilling D3-brane gauge field with constant axiodilaton, so the discussion applies whenever the required $\delta(u)$ dependence of $T_{uu}$ is obtained.}
\begin{align}
  T_{uu}^{\rm sw}=-P_u\delta(u)\mathsf{T}(\mathbf{x}_\perp)e^{4A(y)}\frac{\delta^6(y^m-y^m_{\rm br})}{\sqrt{\t g(y)}}\,. \label{eq:D3GaugeFieldTSW}
\end{align}
The $y$-dependence appearing here is precisely the one entering the completeness relation \eqref{eq:Eigen6DComplete} for our choice of internal basis functions. Therefore, upon expanding the shockwave profile in this basis, the equation for each mode becomes
\begin{align}
  \nabla_\perp^2h_k-m_k^2h_k=2P_u\, \psi_k(y_{\rm br})\mathsf{T}(\mathbf{x}_\perp)\,, \label{eq:D3GaugeFieldHEq}
\end{align}
whose solution is
\begin{align}
  h_k(\mathbf{x}_\perp)=-\frac{2P_u\psi_k(y_{\rm br})}{(2\pi)^2}\int d^2\mathbf{q}_\perp\frac{\bar{\mathsf{T}}(\mathbf{q}_\perp) e^{i\, \langle \mathbf{q}_\perp, \mathbf{x}_\perp\rangle}}{(q_\perp^2+m_k^2)}\,,\quad \bar{\mathsf{T}}(\mathbf{q}_\perp)=\int d^2\mathbf{x}_\perp \mathsf{T}(\mathbf{x}_\perp)e^{-i\, \langle \mathbf{q}_\perp, \mathbf{x}_\perp\rangle}\,. \label{eq:D3GaugeFieldHSol}
\end{align}
In particular, when we specialize to the second class (II) of field strengths, we have $\mathsf{T}=1,\ \bar{\mathsf{T}}=(2\pi)^2\delta^2(q^i)$. So, the corresponding shockwave modes become:\footnote{Here we have used $\nabla_\perp^2(r_\perp^2)=4$.}
\begin{align}
  h_k(\mathbf{x}_\perp)=
  \begin{cases}
  -\frac{2P_u\psi_k(y_{\rm br})}{m_k^2}\,, &  m_k\neq 0\\
  \frac{P_u\psi_0(y_{\rm br})}{2}r_\perp^2\,, & m_0=0
  \end{cases}\,,\quad 
  r_\perp^2=\delta_{ij}x^ix^j\,,\label{eq:D3GaugeFieldHSolII}
\end{align}
up to homogeneous solutions fixed by boundary conditions. For the first class (I) of field strengths, by contrast, the explicit shockwave-mode solutions depend on the choice of harmonic function $f(\mathbf{x}_\perp)$ and may either grow or decay, depending on the boundary conditions imposed.  See discussion in section \ref{sec:4DAsympFlat}.

\subsubsection{Massless point particles}
\label{sec:MlessPPSource}

Here we couple the type IIB supergravity and D3/O3 local source system to a massless point particle propagating in the 10D spacetime. In the 10D Einstein frame, its worldline action is given by:\footnote{Any possible dilaton coupling $e^{a\Phi(X_{\rm pp}(\lambda))}$ multiplying the worldline kinetic term has been absorbed into the einbein $e(\lambda)$, as can be done for a massless particle.}
\begin{align}
  S_{\rm pp}=\frac{1}{2}\int d\lambda\, e^{-1}(\lambda)\, g_{MN}(X_{\rm pp}(\lambda))\frac{dX_{\rm pp}^M}{d\lambda}\frac{dX_{\rm pp}^N}{d\lambda}\,,\quad e(\lambda)=\sqrt{-\gamma_{\lambda\lambda}(\lambda)}\,,
\end{align}
where $\gamma_{\lambda\lambda}(\lambda)$ is the metric on the worldline. Variation with respect to the einbein $e(\lambda)$ imposes the null-trajectory condition, as appropriate for a massless particle:
\begin{align}
  g_{MN}(X_{\rm pp}(\lambda))\frac{dX_{\rm pp}^M}{d\lambda}\frac{dX_{\rm pp}^N}{d\lambda}=0\,. \label{eq:ppNullConstraint}
\end{align}
For our 10D metric \eqref{eq:10Dwarpedgeo}, a consistent null worldline embedding is\footnote{This embedding is null since $g_{vv}=0$. Moreover, with the gauge choice $e(\lambda)=\textrm{constant}$, this embedding also satisfies the $X_{\rm pp}^M$ equations of motion.}
\begin{align}
  u_{\rm pp}(\lambda)=0\,,\quad v_{\rm pp}(\lambda)=\lambda\,,\quad \{x_{\rm pp}^i\,,y_{\rm pp}^m\}=\textrm{constant}\,,
\end{align}
where $\mathbf{x}_{{\rm pp},\perp}$ and $y_{\rm pp}$ denote arbitrary fixed points in the 2D transverse and 6D internal spaces, respectively. Thus, the particle propagates along the $v$-direction.

For the above embedding, choosing the gauge $e(\lambda)=1$, the only nonvanishing contribution to the 10D energy-momentum tensor is computed to be
\begin{align}
  T^{\rm pp}_{uu}=-P_u\delta(u)\delta^2(x^i-x^i_{\rm pp})e^{4A(y)}\frac{\delta^6(y^m-y^m_{\rm pp})}{\sqrt{\t g}}\,,\quad P_u=-\frac{1}{2}\kappa_{10}^2e^{2A(y_{\rm pp})}\,.
\end{align}

Moreover, any possible dilaton coupling of the worldline kinetic term gives a contribution to the dilaton equation of motion proportional to the null constraint \eqref{eq:ppNullConstraint}, and therefore vanishes on shell.

\paragraph{\underline{Shockwave profiles:}} For the point particle source considered above, $T_{uu}^{\rm sw}$ takes the same form as in \eqref{eq:D3GaugeFieldTSW}, with
\begin{align}
  \mathsf{T}(\mathbf{x}_\perp)=\delta^2(x^i-x^i_{\rm pp})\,,\quad \bar{\mathsf{T}}(\mathbf{q}_\perp)=e^{-i\, \langle \mathbf{q}_\perp, \mathbf{x}_{{\rm pp},\perp}\rangle}\,.
\end{align}
Therefore, expanding the shockwave profile in the same basis, the solution for each mode is
\begin{align}
  h_k(\mathbf{x}_\perp)=-\frac{2P_u\psi_k(y_{\rm pp})}{(2\pi)^2}\int d^2\mathbf{q}_\perp\frac{e^{i\, \langle \mathbf{q}_\perp,\, \mathbf{x}_\perp-\mathbf{x}_{{\rm pp},\perp}\rangle}}{(q_\perp^2+m_k^2)}\,. \label{eq:MlessPPHIntRep}
\end{align}
Evaluating the Fourier integral gives
\begin{align}
  h_k(\mathbf{x}_\perp)=
  \begin{cases}
  -\frac{P_u\psi_k(y_{\rm pp})}{\pi}  K_0(m_k r_\perp)\,, &  m_k\neq 0\\
  \frac{P_u\psi_0(y_{\rm pp})}{\pi}  \ln(\frac{r_\perp}{a_\perp})\,, & m_0=0
  \end{cases}\,,\quad 
  r_\perp^2=\delta_{ij}(x^i-x_{\rm pp}^i)(x^j-x_{\rm pp}^j)\,, \label{eq:MlessPPHSol}
\end{align}
up to homogeneous solutions fixed by boundary conditions (see discussion in  section \ref{sec:4DAsympFlat}). Here $a_\perp>0$ is an arbitrary constant, and $K_0$ denotes the modified Bessel function of the second kind.

\subsection{4D asymptotic flatness}
\label{sec:4DAsympFlat}

In this subsection, we discuss the asymptotic structure of the constructed 10D warped geometry. By 4D asymptotic flatness, we mean that the 4D component of the metric approaches Minkowski space, up to the overall warp factor, while the internal compact geometry remains nontrivial. There are two relevant aspects: the geometry away from the shock hypersurface and the behavior of the shock profile at large transverse distance.

In our constructions above, the impulsive shockwave profile takes the form
\begin{align}
  H(u,\mathbf{x}_\perp,y)=\delta(u)\left[\frac{h_0(\mathbf{x}_\perp)}{\sqrt{V_{\rm w}}}+\sum_{k\neq 0} h_k(\mathbf{x}_\perp)\psi_k(y)\right]\,.
\end{align}
Due to the standard $\delta(u)$ factor, both the in-region, $u<0$, and the out-region, $u>0$, coincide with the geometry of the warped Minkowski compactification (i.e., \eqref{eq:10Dwarpedgeo} with $H=0$).

Furthermore, we may require transverse asymptotic flatness, namely that the modes $h_k$, $k=0,1,\dots$ fall off as the transverse distance $r_\perp$ from the source tends to infinity. Since the shockwave profile depends on the source, we discuss this condition case by case below.

For D3-brane gauge fields as the source, the modes $h_k$ in \eqref{eq:D3GaugeFieldHSol} depend on the two classes of field strengths given in \eqref{eq:D3GaugeFieldSol}. For the first class (I), the general real solution for the harmonic function $f(\mathbf{x}_\perp)$ is given by:\footnote{Obtained by expanding a locally holomorphic function $F(z)$ with $z=x^1+ix^2=r_\perp e^{i\theta_\perp}$ in a Laurent series and taking $f=\textrm{Re}F$. The logarithmic term is added separately.}
\begin{align}
  f(r_\perp,\theta_\perp)=a_0+b_0\ln r_\perp+ \sum_{n\in\mathbb{Z},\, n\neq 0} \frac{a_n}{n}r_\perp^{-n}\cos(n\theta_\perp) +\frac{b_n}{n}r_\perp^{-n}\sin(n\theta_\perp)\,,
\end{align}
with all coefficients real. Note that the logarithmic term is allowed on a punctured transverse 2-plane domain. However, if we demand $f\to 0$ as $r_\perp\to\infty$, up to an irrelevant additive constant, we set $b_0=0$ and drop the growing multipoles with $n<0$. The constant term $a_0$ does not contribute to $T_{uu}\propto \mathsf{T}(\mathbf{x}_\perp)=\delta^{ij}\partial_i f\,\partial_j f$. The resulting solution is valid on the punctured plane $r_\perp>0$. For simplicity, we now compute $h_k$ by retaining a single decaying multipole $a_n$ with $n>0$. In this case, we obtain $\mathsf{T}(\mathbf{x}_\perp)=a_n^2 r_\perp^{-2 (n+1)}$. Without passing to Fourier space, the modes $h_k$ can be obtained directly from their governing equation \eqref{eq:D3GaugeFieldHEq}:\footnote{For the zero mode, we use $\nabla_\perp^2(r_\perp^{-2n})=4n^2r_\perp^{-2(n+1)}$. For the massive modes, the asymptotic behavior is obtained from a series solution around $r_\perp=\infty$.}
\begin{align}
  h_0=\frac{P_u \psi_0(y_{\rm br}) a_n^2}{2 n^2  r_\perp^{2 n}}\,,\quad h_k\underset{r_\perp\to\infty}{\simeq} -\frac{2 P_u \psi_k(y_{\rm br}) a_n^2}{m_k^2  r_\perp^{2 n+2}}\,,
\end{align}
up to homogeneous solutions chosen to be compatible with the required falloff at transverse infinity; for example, a term proportional to $K_0(m_k r_\perp)$ may be added to the massive modes. Now, for the second class (II) of field strengths, the shockwave mode profiles given in \eqref{eq:D3GaugeFieldHSolII} do not satisfy transverse asymptotic flatness. 

For a massless point particle source, the massive shockwave modes given in \eqref{eq:MlessPPHSol} fall off at transverse infinity, since $K_0(m_k r_\perp)\sim \sqrt{\pi/(2m_k r_\perp)}\, e^{-m_k r_\perp}$ at large $r_\perp$, whereas the massless zero mode has the usual logarithmic behavior in two transverse dimensions. Therefore, transverse asymptotic flatness, in the strict sense defined above, is not satisfied due to the zero mode.

\section{Graviton mediated amplitudes}
\label{sec:GravMedAmp}

Having constructed warped type IIB shockwave backgrounds in section~\ref{sec:IIBShockwaveSol}, we now study the propagation of a massless probe particle across these geometries and extract the corresponding graviton mediated scattering amplitudes in the high energy, small angle limit. The relation between gravitational shockwave time delays and scattering amplitudes in the eikonal approximation is well established \cite{Kabat:1992tb,Camanho:2014apa}. Here we follow the conventions and approach of \cite{Camanho:2014apa}, and apply this method to warped type IIB flux compactifications, where the gravitational exchange is governed by the spectrum of the weighted internal eigenvalue problem \eqref{eq:OrthoNormEigen6D}.

In our constructions, the shockwaves are localized at $u=0$, with their sources propagating along the $v$-direction. We consider an incoming massless probe particle initially propagating along the opposite null direction, i.e. along increasing $u$, and crossing the shockwave at transverse position $\mathbf{x}_{{\rm pr},\perp}$ and internal position $y_{\rm pr}$. We denote by $\mathbf{b}_\perp$ the transverse displacement of the probe relative to a chosen reference point of the source profile, with $b_\perp^2=\delta_{ij}b_\perp^ib_\perp^j$, and refer to $b_\perp$ as the impact parameter. The covariant lightcone momentum components of the source and probe are denoted by $p_u<0$ and $p_v<0$, respectively, where the negative signs follow from our metric signature and the positive energies of the particles.\footnote{The covariant momentum components are $p_u=(p_0-p_3)/2$ and $p_v=(p_0+p_3)/2$, where $p_0,p_3$ denote the corresponding Cartesian components. In the collinear limit, a massless source moving along the positive $x^3$-direction has $p_0=-E_{\rm sr}$, $p_3=E_{\rm sr}$, giving $p_u=-E_{\rm sr}<0$, while a probe moving along the negative $x^3$-direction has $p_0=-E_{\rm pr}$, $p_3=-E_{\rm pr}$, giving $p_v=-E_{\rm pr}<0$. Small transverse momentum components introduce subleading corrections to these relations.} We denote by $\mathbf{p}_\perp$ the transverse momentum transfer.

The high energy, small angle scattering regime is characterized by \cite{Camanho:2014apa}
\begin{align}
  s\simeq 4p_up_v>0\,,\quad t\simeq -p_\perp^2\,,\quad \frac{|t|}{s}\to 0\,, \label{eq:SWScatKinematics}
\end{align}
where the Mandelstam invariants are defined using the 4D unwarped kinematics. The approximations hold to leading order in $|t|/s$.

For the 10D geometry \eqref{eq:10Dwarpedgeo}, with the shockwave profile $H(u,\mathbf{x}_\perp,y)=\delta(u)h(\mathbf{x}_\perp,y)$, the massless probe experiences a shift in its $v$-coordinate upon crossing $u=0$, given by
\begin{align}
  \Delta v=h(\mathbf{x}_{{\rm pr},\perp},y_{\rm pr})\,. \label{eq:SWTimeDelay}
\end{align}
Following the dictionary of \cite{Camanho:2014apa}, the graviton mediated tree-level scattering amplitude in the high energy, small angle scattering regime can be extracted from the eikonal phase $\delta$ as
\begin{align}
  &A_{\rm tree}(s,t;y_{\rm pr})= 2s\int d^2\mathbf{b}_\perp\, \delta(\mathbf{b}_\perp,y_{\rm pr},s)\, e^{-i\langle \mathbf{p}_\perp,\mathbf{b}_\perp\rangle}\,, \nn\\
  &\delta(\mathbf{b}_\perp,y_{\rm pr},s)= -p_v\Delta v(\mathbf{b}_\perp,y_{\rm pr})\,. \label{eq:SWEikonalAmpRelation}
\end{align}
Here $\Delta v(\mathbf{b}_\perp,y_{\rm pr})$ denotes the shift in \eqref{eq:SWTimeDelay}, expressed in terms of the transverse displacement relative to the chosen reference point of the source. We now evaluate this amplitude using the shockwave profiles constructed in section \ref{sec:IIBShockwaveSol}.

\subsection{D3-brane gauge field shockwaves}

We first consider the shockwaves sourced by the null gauge field configurations on spacefilling D3-branes. Using the shockwave profiles \eqref{eq:D3GaugeFieldHSol}, the eikonal phase in \eqref{eq:SWEikonalAmpRelation} can be obtained as
\begin{align}
  \delta_{\rm D3}
  =2P_up_v\sum_k\psi_k(y_{\rm br})\psi_k(y_{\rm pr}) \int\frac{d^2\mathbf{q}_\perp}{(2\pi)^2} \frac{\bar{\mathsf{T}}(\mathbf{q}_\perp)e^{i\langle \mathbf{q}_\perp,\mathbf{b}_\perp\rangle}}{q_\perp^2+m_k^2}\,,\quad \mathbf{b}_\perp=\mathbf{x}_{{\rm pr},\perp}\,. \label{eq:D3EikonalPhase}
\end{align}
In identifying $\mathbf{b}_\perp$ in the above expression, we have placed the reference point of the source profile at $\mathbf{x}_\perp=0$. For class (I), this corresponds to the center of the multipole configuration, whereas for the transversely homogeneous class (II), the reference point is arbitrary. The Fourier representation is formal for the singular class (I) profiles and the zero mode of class (II), which require a suitable regularization or distributional prescription, as discussed below.

To express the eikonal phase in terms of $s$, we identify the total covariant lightcone momentum $p_u$ carried by the D3-brane gauge field source. From \eqref{eq:D3GaugeFieldTSW}, we formally obtain\footnote{Note that $P_u$ as given in \eqref{eq:D3GaugeFieldT-I-II} is finite, however $p_u$ requires regularization.}
\begin{align}
  p_u=\frac{P_u}{\kappa_{10}^2}\int d^2\mathbf{x}_\perp\,\mathsf{T}(\mathbf{x}_\perp)
  =\frac{P_u}{\kappa_{10}^2}\bar{\mathsf{T}}(0)\,, \label{eq:D3SourceMomentum}
\end{align}
where contributions from multiple D3-branes, when present, are understood to be included in $P_u$. Thus, using $s\simeq4p_up_v$, we obtain
\begin{align}
  \delta_{\rm D3}(\mathbf{b}_\perp,y_{\rm pr},s)
  =\frac{\kappa_{10}^2s}{2} \sum_k\psi_k(y_{\rm br})\psi_k(y_{\rm pr}) \int\frac{d^2\mathbf{q}_\perp}{(2\pi)^2} \frac{\bar{\mathsf{T}}(\mathbf{q}_\perp)}{\bar{\mathsf{T}}(0)} \frac{e^{i\langle \mathbf{q}_\perp,\mathbf{b}_\perp\rangle}}{q_\perp^2+m_k^2}\,. \label{eq:D3EikonalPhaseNorm}
\end{align}
Substituting this phase into \eqref{eq:SWEikonalAmpRelation} and performing the Fourier integrals over $\mathbf{b}_\perp,\mathbf{q}_\perp$ respectively, we obtain the tree-level scattering kernel:
\begin{align}
  A_{\rm tree}^{\rm D3}(s,t;y_{\rm pr})=\frac{\bar{\mathsf{T}}(\mathbf{p}_\perp)}{\bar{\mathsf{T}}(0)}\left[-\frac{8\pi G_4 s^2}{t}+ \kappa_{10}^2s^2 \sum_{k\neq 0}\frac{\psi_k(y_{\rm br})\psi_k(y_{\rm pr})}{m_k^2-t}\right]\,,\quad \frac{\kappa_{10}^2}{V_{\rm w}}\equiv 8\pi G_4\,. \label{eq:D3EikonalAmp}
\end{align}
For the rotationally symmetric transverse source profiles $\mathsf{T}$ considered below, $\bar{\mathsf{T}}(\mathbf{p}_\perp)$ depends only on $p_\perp^2\simeq-t$. The first term represents massless graviton exchange and reproduces the standard Einstein gravity tree-level amplitude when $\bar{\mathsf{T}}(\mathbf{p}_\perp)/\bar{\mathsf{T}}(0)$ becomes unity, while the sum over $k\neq0$ accounts for massive KK graviton exchanges.

We now evaluate the formal ratio $\bar{\mathsf{T}}(\mathbf{p}_\perp)/\bar{\mathsf{T}}(0)$ appearing in \eqref{eq:D3EikonalAmp} for the two classes of D3-brane gauge field sources. For class (I), consider the single decaying multipole source $\mathsf{T}(\mathbf{x}_\perp)=a_n^2r_\perp^{-2(n+1)}$ with $n>0$ discussed in section \ref{sec:4DAsympFlat}. Both $\bar{\mathsf{T}}(\mathbf{p}_\perp)$ and $\bar{\mathsf{T}}(0)$ diverge due to the singularity at $r_\perp=0$. To evaluate their ratio, we introduce a transverse cutoff $\varepsilon_\perp>0$, restricting the source profile to $r_\perp\geq\varepsilon_\perp$. We then obtain
\begin{align}
  \frac{\bar{\mathsf{T}}_{\varepsilon_\perp}(\mathbf{p}_\perp)}{\bar{\mathsf{T}}_{\varepsilon_\perp}(0)}= 2n\varepsilon_\perp^{2n}\int_{\varepsilon_\perp}^{\infty}\frac{dr_\perp}{r_\perp^{2n+1}}J_0(p_\perp r_\perp) \simeq 1+\mathcal{O}\left((p_\perp\varepsilon_\perp)^2|\ln(p_\perp\varepsilon_\perp)|\right) \longrightarrow 1\,,\quad \varepsilon_\perp\to 0\,,
\end{align}
where $J_0$ is the Bessel function of the first kind, and the limit is taken at fixed $p_\perp$. Although this limit is independent of $a_n$, we evaluate the scattering kernel at fixed $s$, keeping $p_u$ fixed as $\varepsilon_\perp\to0$ (for fixed $p_v$). From \eqref{eq:D3SourceMomentum}, this requires $a_n^2\propto\varepsilon_\perp^{2n}$ for fixed $P_u$. Substituting the above result into \eqref{eq:D3EikonalAmp}, we obtain
\begin{align}
  A_{\rm tree}^{\rm D3,I}(s,t;y_{\rm pr}) \underset{\varepsilon_\perp\to0}{\longrightarrow} -\frac{8\pi G_4 s^2}{t}+ \kappa_{10}^2s^2 \sum_{k\neq 0}\frac{\psi_k(y_{\rm br})\psi_k(y_{\rm pr})}{m_k^2-t}\,.
\end{align}
Thus, the regularized class (I) source reproduces the standard Einstein gravity tree-level amplitude together with the massive KK graviton contributions, independently of the multipole index $n$.

For class (II), the source profile is $\mathsf{T}=1$, whose Fourier transform is $\bar{\mathsf{T}}(\mathbf{p}_\perp)=(2\pi)^2\delta^2(\mathbf{p}_\perp)$. Consequently, the ratio in \eqref{eq:D3EikonalAmp} is not well defined. We regulate this configuration by restricting the source to a disk of radius $R_\perp>0$, obtaining
\begin{align}
  \frac{\bar{\mathsf{T}}_{R_\perp}(\mathbf{p}_\perp)}{\bar{\mathsf{T}}_{R_\perp}(0)}=\frac{2J_1(p_\perp R_\perp)}{p_\perp R_\perp} \longrightarrow0\,,\quad R_\perp\to\infty\,,
\end{align}
where $J_1$ is the Bessel function of the first kind. Thus, at fixed $s$ and $t<0$, the tree-level scattering kernel \eqref{eq:D3EikonalAmp} formally vanishes as $R_\perp\to\infty$. For the original homogeneous configuration, however, the total source momentum $p_u$ diverges with the transverse area, as follows from \eqref{eq:D3SourceMomentum}.

The above results show that, as the transverse cutoff radius is taken to zero at fixed $p_u$, the regularized class (I) source approaches a pointlike energy-momentum distribution in the transverse directions.\footnote{I.e., as $\varepsilon_\perp\to0$, the regularized profile $\mathsf{T}_{\varepsilon_\perp}(\mathbf{x}_\perp)$ approaches $(\kappa_{10}^2p_u/P_u)\delta^2(\mathbf{x}_\perp)$ in the distributional sense, with $a_n\propto\varepsilon_\perp^n$ at fixed $p_u,P_u$.} Its scattering kernel therefore agrees with that of a massless point particle, as we will see in the next subsection. In contrast, as the regulating disk is extended over the entire transverse plane, the homogeneous class (II) source has divergent total momentum, while its regulated scattering kernel formally vanishes at fixed $s$ and $t<0$.

\subsection{Massless point particle shockwave}

We now consider the shockwave sourced by a massless point particle. Using the shockwave profiles \eqref{eq:MlessPPHSol} and the relation \eqref{eq:SWEikonalAmpRelation}, together with $P_u=\kappa_{10}^2p_u$ and $s\simeq4p_up_v$, we obtain the eikonal phase
\begin{align}
  \delta_{\rm pp}(\mathbf{b}_\perp,y_{\rm pr},s)=\frac{\kappa_{10}^2s}{4\pi}\left[-\psi_0(y_{\rm pp})\psi_0(y_{\rm pr})\ln\left(\frac{b_\perp}{a_\perp}\right) +\sum_{k\neq0}\psi_k(y_{\rm pp})\psi_k(y_{\rm pr})K_0(m_kb_\perp)\right],
\end{align}
where $\mathbf{b}_\perp=\mathbf{x}_{{\rm pr},\perp}-\mathbf{x}_{{\rm pp},\perp}$. Substituting this phase into \eqref{eq:SWEikonalAmpRelation} and performing the Fourier integrals, we obtain the tree-level scattering kernel
\begin{align}
  A_{\rm tree}^{\rm pp}(s,t;y_{\rm pr})=-\frac{8\pi G_4s^2}{t} +\kappa_{10}^2s^2\sum_{k\neq0}\frac{\psi_k(y_{\rm pp})\psi_k(y_{\rm pr})}{m_k^2-t}\,,\quad \frac{\kappa_{10}^2}{V_{\rm w}}\equiv 8\pi G_4\,. \label{eq:PPEikonalAmp}
\end{align}
The Fourier integral of the logarithmic zero-mode profile in position space is not convergent as an ordinary integral and requires a mass regulator, unlike the integrals for the massive modes. Alternatively, using the momentum-space representation \eqref{eq:MlessPPHIntRep}, we can first perform the impact-parameter integral, which gives $(2\pi)^2\delta^{(2)}(\mathbf{q}_\perp-\mathbf{p}_\perp)$, and then the $\mathbf{q}_\perp$ integral, directly obtaining the same result for $t<0$. Here the arbitrary constant $a_\perp$ in the massless zero-mode profile does not contribute for $t<0$. This result agrees with the limiting class (I) scattering kernel obtained in the previous subsection, upon identifying $y_{\rm pp}=y_{\rm br}$.

\section{Discussions}
\label{sec:Discussions}

To conclude, this work achieves two things. First, we construct exact gravitational shockwave solutions in 10D warped type IIB flux compactifications with local D3-branes and O3-planes sources. Starting from an arbitrary GKP Calabi-Yau orientifold compactification, we consider a 10D metric of the form \eqref{eq:10Dwarpedgeo}, where the shockwave profile can have nontrivial dependence on both the transverse and internal coordinates. We show that the flux and axiodilaton equations are satisfied by the same mechanism as in GKP, and the warp factor continues to satisfy the GKP Poisson equation \eqref{eq:WarpPoisson}. The remaining Einstein equations are also satisfied as in GKP, while the only additional condition arises from the $uu$-component of the Einstein equations. This gives a sourced equation for the shockwave profile, which we solve using the weighted eigenfunction decomposition \eqref{eq:OrthoNormEigen6D}. The corresponding eigenfunctions are precisely the internal wavefunctions of 4D KK gravitons, and the resulting equations for the individual modes reduce to independent 2D modified Helmholtz equations for massive modes and a Poisson equation for the zero mode. We identify two classes of null gauge field configurations on spacefilling D3-branes whose DBI energy-momentum tensors provide the required source, and also consider another source by coupling the 10D geometry to a massless point particle, see section~\ref{sec:SWSourceProfile}. A crucial ingredient in our construction is the arrangement of null gauge field configurations on D3-branes in pairs of opposite signs, exploiting the cancellation of their linear contributions to the flux equations while their additive quadratic contributions to the energy-momentum tensor support the shockwave geometry. We obtain the shockwave profiles for both types of sources explicitly. For a point-particle source, the massive modes decay exponentially at large transverse distances, while the massless mode has the usual logarithmic behaviour in two transverse dimensions (section~\ref{sec:4DAsympFlat}).

Second, we compute the corresponding tree-level graviton mediated scattering amplitudes in the high energy, small angle regime (section~\ref{sec:GravMedAmp}). Since a worldsheet CFT description of GKP warped compactifications is not known, a worldsheet computation of string scattering amplitudes in these backgrounds is not presently available. We instead extract the graviton mediated amplitudes directly from the 10D supergravity description, using the coordinate shift experienced by a massless probe crossing the shockwave, together with the eikonal relation \eqref{eq:SWEikonalAmpRelation}. The resulting scattering kernel contains the usual massless 4D graviton exchange and the full tower of massive KK graviton exchanges. The latter contributions depend explicitly on the internal positions of the source and probe through the corresponding eigenfunctions, as shown in \eqref{eq:D3EikonalAmp} and \eqref{eq:PPEikonalAmp}. We further show that, in an appropriate regulated limit, the first class of D3-brane gauge field sources reproduces the same scattering kernel as a massless point particle located at the same internal position.

In what follows, we discuss a few aspects of our work along with some possible future directions:

\subsection{Additional IIB shockwave sources}

In section \ref{sec:SWSourceProfile}, we have detailed two types of shockwave sources, one of which arises from within type IIB string theory itself, namely, gauge fields living on spacefilling D3-branes. It would be interesting to identify other such sources, which need not be localized on the internal manifold.

A simple example can be constructed in the absence of 3-form fluxes, i.e. $H_3=F_3=0$, in which case the D3-brane tadpole cancellation condition requires the total charge of the D3-branes and O3-planes to vanish, see \eqref{eq:WarpPoisson}. In this setup, keeping the $C_0$ axion constant, one may allow the dilaton to depend on the 4D noncompact coordinates, $\Phi(x)$, whose equation of motion reduces to $\h\nabla^{\h 2}\Phi=0$. In particular, for the choice $\Phi=\Phi(u)$, this equation is identically satisfied, and the only nonvanishing component of the dilaton contribution to the energy-momentum tensor \eqref{eq:SUGRAEinsteinEq} is $T^1_{uu}=(\partial_u\Phi)^2/2$. The remaining equations of motion and Bianchi identities are satisfied as in section \ref{sec:IIBShockwaveGen}. Thus, by considering a regulated dilaton profile for which $(\partial_u\Phi)^2$ approaches a delta function profile in $u$, one obtains the required source for the shockwave geometry. Note that, unlike the sources considered in section \ref{sec:SWSourceProfile}, the dilaton configuration considered here is independent of the internal coordinates and therefore sources only the massless KK graviton mode.

In the above construction, we have set $G_3=0$ so that the 4D spacetime dependence of the dilaton does not affect the ISD condition in \eqref{eq:GKPFluxesTau}. To generalize this construction to backgrounds with nonvanishing 3-form fluxes, one may consider flux choices for which the dilaton remains a modulus (see also section \ref{sec:DiscussCRG} for the relevance of such compactifications). In such compactifications, deformations of the axiodilaton preserving the ISD condition on the internal 3-form flux necessarily involve complex structure deformations of the internal manifold \cite{Frey:2025rvf}. Accordingly, in constructing shockwave solutions sourced by these moduli, one needs to account for the spacetime dependence of the various coupled 10D fields and their backreaction on the geometry. More generally, it would be interesting to explore the possibility of constructing shockwave solutions sourced by the unstabilized moduli of warped type IIB flux compactifications. In this regard, exact nonlinear pp-wave solutions involving the volume modulus have been constructed in \cite{Frey:2008xw}, while the 10D field configurations associated with axion-like moduli and geometric moduli of the internal manifold have been studied at the linearized level in \cite{Frey:2013bha,Frey:2025rvf}. We leave a systematic investigation of shockwave solutions involving these degrees of freedom for future work.

\subsection{On the graviton mediated amplitudes}

In section \ref{sec:GravMedAmp}, we have considered a massless probe particle crossing the shockwave at an internal position $y_{\rm pr}$, and used the coordinate shift \eqref{eq:SWTimeDelay} to determine the eikonal phase in \eqref{eq:SWEikonalAmpRelation}. However, whether this geometric coordinate shift gives the time shift experienced by a scalar probe, and thereby determines the corresponding eikonal phase, depends, in general, on how the scalar couples to gravity (see, e.g., \cite{Camanho:2014apa,Edelstein:2021jyu}). In our setup, one may consider scalar degrees of freedom arising from the compactification of type IIB fields, or couple an additional scalar field to the 10D type IIB system, similar to the coupling of a massless point particle in section \ref{sec:MlessPPSource}. Consistent with the two derivative type IIB framework considered in this work, we restrict the scalar couplings to the same derivative order in this discussion. Moreover, we consider the propagation of the scalar in the constructed shockwave backgrounds in the probe approximation without modifying the backgrounds themselves.

For the former possibility, one needs to obtain the 4D effective action for the scalar $\phi(x)$ under consideration, taking into account the fluctuations of the relevant 10D fields. At the two derivative level, a scalar can have nonminimal couplings to the 4D Ricci scalar, as well as independent couplings to the massive KK gravitons, schematically:\footnote{We do not include a scalar potential $V(\phi)$ as we are interested in linearized equation of motion of a massless scalar probe.}
\begin{align}
  \mathcal L_4=-\frac{1}{2}\h g^{\mu\nu}\partial_\mu\phi\partial_\nu\phi-f(\phi)\h R+\frac{1}{2}\sum_{k\neq 0}c_k\gamma^{(k)\h\mu\h\nu}\partial_\mu\phi\partial_\nu\phi\,,
  \label{eq:4DScalarProbeLagrangian}
\end{align}
excluding the volume factor. Here $\h g_{\mu\nu}$ refers to the background shockwave metric and $\gamma^{(k)}_{\mu\nu}$ denotes the massive KK graviton mode given by $\gamma^{(k)}_{\mu\nu}=\delta(u)h_k(\mathbf{x}_\perp)\delta^u_\mu\delta^u_\nu$. For a massless scalar, the linearized scalar equation of motion resulting from such couplings takes the form
\begin{align}
  \left[-4\partial_u\partial_v-4H\partial_v^2+\nabla_\perp^2-\zeta\h R-4\delta(u)\sum_{k\neq 0}c_kh_k\partial_v^2\right]\phi=0\,,
  \label{eq:4DScalarProbeEOM}
\end{align}
where $\zeta$ denotes a possible nonminimal coupling to gravity, while $c_k$ parametrize the additional cubic couplings of the scalar to the massive KK gravitons. Since $\h R=0$ for the shockwave geometries constructed in section~\ref{sec:IIBShockwaveSol}, the nonminimal curvature coupling does not affect the propagation of the scalar. However, the last term in \eqref{eq:4DScalarProbeEOM} can modify the time shift experienced by the scalar (see the arguments of \cite{Camanho:2014apa,Edelstein:2021jyu}), and consequently the scattering kernels \eqref{eq:D3EikonalAmp} and \eqref{eq:PPEikonalAmp} are modified by the replacement $\psi_k(y_{\rm pr})\to\psi_k(y_{\rm pr})+c_k$ for $k\neq 0$. In general, the cubic couplings of the scalar to the massive KK gravitons entering the tree-level graviton mediated amplitudes depend on the scalar under consideration. It would be interesting to determine these couplings ($c_k$) through dimensional reduction for specific scalar degrees of freedom arising from type IIB compactifications. We leave this for future work.

For the latter possibility, consider a massless scalar $\phi(X)$ minimally coupled to the 10D metric \eqref{eq:10Dwarpedgeo}. The corresponding equation of motion takes the form
\begin{align}
  \nabla^2\phi=0\quad\Longrightarrow\quad
  \left[-4\partial_u\partial_v-4H\partial_v^2+\nabla_\perp^2+e^{4A}\t\nabla^{\t 2}\right]\phi=0\,.
  \label{eq:10DScalarProbeEOM}
\end{align}
Note that the first three terms in the scalar equation of motion are the same as in \cite{Camanho:2014apa,Edelstein:2021jyu}, while the additional term involving internal derivatives is independent of $H$. Moreover, a possible nonminimal coupling of the scalar to the 10D Ricci scalar does not modify the $H$-dependence of the scalar equation of motion, since the 10D Ricci scalar for our shockwave geometries is independent of $H$. Thus, following the arguments of \cite{Camanho:2014apa,Edelstein:2021jyu}, the time shift experienced by the scalar and the corresponding eikonal phase are given by \eqref{eq:SWTimeDelay} and \eqref{eq:SWEikonalAmpRelation}, respectively. Note that the couplings of the scalar to the massive KK gravitons in this case are already incorporated through its coupling to the 10D metric.

\subsection{Classical Regge Growth Conjecture}
\label{sec:DiscussCRG}

The classical Regge growth (CRG) conjecture states that the tree-level scattering amplitudes in physically consistent theories cannot grow faster than $s^2$ in the Regge limit, i.e. $s\to\infty$ at fixed $t$ \cite{Chowdhury:2019kaq,Chandorkar:2021viw}. In connection with the question of uniqueness of consistent tree-level graviton S-matrices, raised by Minwalla at Strings 2024 and revisited at Strings 2026 \cite{Strings2024:OpenQuestions,Strings2026:ConcludingRemarks}, it has been suggested to study graviton scattering in warped string compactifications where the dilaton is a modulus. In the context of warped type IIB flux compactifications, such backgrounds can be obtained by appropriate choices of the 3-form flux quanta, as systematically found in \cite{Cicoli:2022vny} (and also discussed in \cite{Frey:2025rvf}). Note that the shockwave constructions and the subsequent analysis in this work also apply to such flux choices, since our constructions hold for arbitrary GKP compactifications at the level of the two derivative type IIB theory. We therefore discuss to what extent our results address the CRG conjecture in such compactifications.

In the absence of a conventional worldsheet CFT description of warped type IIB flux compactifications, a direct worldsheet computation of scattering amplitudes in these backgrounds is not presently available. The shockwave approach adopted in this work provides an alternative way of extracting the graviton mediated amplitudes in the eikonal regime. As can be seen from the scattering kernels \eqref{eq:D3EikonalAmp} and \eqref{eq:PPEikonalAmp} obtained in section \ref{sec:GravMedAmp}, the graviton mediated amplitudes considered in this work exhibit $s^2$ growth at fixed $t$, consistent with the CRG conjecture, even in the presence of the entire tower of massive KK graviton exchanges. The effects of warping and background fluxes enter through the 4D Newton constant and the masses and internal wavefunctions of the KK gravitons, without modifying the Regge growth of the amplitudes. However, the Regge limit considered here should be understood within the classical two derivative theory, rather than as the Regge limit of the full string amplitudes at finite $\alpha'$. Moreover, in order to address the aforementioned questions, one needs to study scattering amplitudes with gravitons as external states for arbitrary choices of their polarizations. In computing such amplitudes, in addition to the graviton exchanges, one needs to account for the exchanges of other degrees of freedom arising from the compactification, as well as the relevant contact interactions, which may be important for cancellations of terms growing faster than $s^2$. Within the shockwave approach adopted in this work, it would be interesting to construct more general backgrounds sourced by massless and massive KK gravitons with arbitrary polarizations, allowing for nontrivial profiles of all the 10D fields coupled to the sources, including those associated with the moduli of the compactification, and accounting for their backreaction on the geometry. By studying the propagation of polarized graviton probes in such backgrounds, taking into account the coupled fluctuations of the relevant 10D fields, one could investigate the contributions from the exchanges of different degrees of freedom in the Regge regime and whether the resulting scattering amplitudes exhibit the Regge growth expected from the CRG conjecture.

An alternative, more direct but calculationally demanding approach is to compute the scattering amplitudes from the 4D effective theory, a direction that we leave for future work and discuss below. In the context of warped compactifications of 5D gravity in the Randall--Sundrum framework, tree-level scattering amplitudes of massive KK gravitons have been computed directly from the cubic and quartic interactions in the 4D effective theory \cite{SekharChivukula:2019yul,SekharChivukula:2019qih,Chivukula:2022tla}. While these works investigate the high energy behaviour of the amplitudes at fixed scattering angle, related investigations in unwarped compactifications of pure Einstein gravity on general Ricci-flat manifolds have been carried out in \cite{Bonifacio:2019ioc,Quirant:2024ian}, with the latter explicitly addressing the CRG conjecture. It would be interesting to follow a similar approach in warped type IIB flux compactifications and investigate the behaviour of the amplitudes at fixed $t$. This would require a systematic dimensional reduction of the relevant interactions among the various KK modes and moduli arising from the 10D type IIB fields. Another possible avenue would be to compute scattering amplitudes in these backgrounds using the recent string field theory constructions of warped flux compactifications \cite{Cho:2023mhw}.

\acknowledgments

We thank Andrew R. Frey for reading an earlier version of the manuscript and for providing valuable comments.
RM is supported by the National Natural Science Foundation of China (NSFC) under Grant No. 12247103. NA is supported by NSERC via Subatomic Physics Discovery Grant 2026-00042. 
We acknowledge the use of ChatGPT (OpenAI) as an assistive tool in preparing this manuscript, primarily for cross-checking algebraic manipulations and internal consistency, and for refining the presentation.

\appendix

\section{Conventions}
\label{app:Conven}

Notation and conventions used throughout the paper are collected in table~\ref{tab:Conven}.
\begingroup
\footnotesize
\renewcommand{\arraystretch}{2.00}

\begin{longtable}[c]{@{}p{0.25\textwidth}p{0.72\textwidth}@{}}
\hline
\textbf{Item} & \textbf{Convention/Definition} \\
\hline\hline
\endfirsthead

\hline
\textbf{Item} & \textbf{Convention/Definition} \\
\hline\hline
\endhead

Signature
&
Mostly plus: $(-,+,+,+,\ldots)$
\\

Coordinates
&
$x^\mu:\ {\rm 4D},\qquad
y^m:\ {\rm 6D},\qquad
X^M=\{x^\mu,y^m\}:\ {\rm 10D}$
\newline
4D coordinates may be Cartesian $\{x^0,x^1,x^2,x^3\}$
or lightcone $\{u,v,x^i\}$
\\

Indices
&
$\mu,\nu,\ldots:\ {\rm 4D},\quad
i,j,\ldots:\ {\rm transverse\ 2D},\quad
m,n,\ldots:\ {\rm 6D},\quad
M,N,\ldots:\ {\rm 10D}$
\\

Exterior derivatives
&
$\h d:\ {\rm 4D}\ (x^\mu),\qquad
d_\perp:\ {\rm transverse\ 2D}\ (x^i),\qquad
\t d:\ {\rm 6D}\ (y^m)$
\\

Metrics and determinants
&
$\h g_{\mu\nu},\ \h g^{\mu\nu}:\ {\rm 4D},
\qquad
\t g_{mn},\ \t g^{mn}:\ {\rm 6D},
\qquad
g_{MN},\ g^{MN}:\ {\rm 10D}$
\newline
$\h g\equiv\det(\h g_{\mu\nu}),
\qquad
\t g\equiv\det(\t g_{mn}),
\qquad
g\equiv\det(g_{MN})$
\\

Hat/tilde convention
&
A hat (tilde) on a covariant derivative or raised index denotes the use
of the 4D (6D) metric, or its inverse as appropriate
\\

Differential operators
&
$\displaystyle
\h\nabla^{\h 2}
 \equiv \h\nabla^{\h\mu}\h\nabla_\mu,
\qquad
\t\nabla^{\t 2}
 \equiv \t\nabla^{\t m}\t\nabla_m,
\qquad
\nabla_\perp^2\equiv\delta^{ij}\partial_i\partial_j=\sum_{i=1,2}(\frac{\partial}{\partial x^i})^2$
\\

Transverse contractions
&
$\displaystyle
a_\perp^2\equiv\delta_{ij}a^ia^j,
\qquad
\langle \mathbf{a}_\perp,\mathbf{b}_\perp\rangle\equiv\delta_{ij}a^ib^j$
\newline
for vectors $\mathbf{a}_\perp=(a^i),\, \mathbf{b}_\perp=(b^i)$ in the transverse 2D Euclidean space
\\

$[i,j]$-form
&
An $(i+j)$-form in 10D with $i$ legs along the 4D noncompact spacetime and $j$ legs along the 6D internal space
\\

Form components
&
$\displaystyle
A_p=\frac{1}{p!}
A_{k_1\cdots k_p}\,
dx^{k_1}\wedge\cdots\wedge dx^{k_p}$
\newline
The form degree is suppressed when writing components
\\

Volume forms
&
$\displaystyle
\h\epsilon
 \equiv \frac{\sqrt{-\h g}}{4!}
 \epsilon_{\mu_1\cdots\mu_4}
 dx^{\mu_1}\wedge\cdots\wedge dx^{\mu_4},
\qquad
\epsilon_{0123}=+1$
\\
&
$\displaystyle
\t\epsilon
 \equiv \frac{\sqrt{\t g}}{6!}
 \epsilon_{m_1\cdots m_6}
 dy^{m_1}\wedge\cdots\wedge dy^{m_6}$
\\

Levi-Civita symbol
&
$\epsilon_{k_1\cdots k_n}=\epsilon^{k_1\cdots k_n}$ denotes the totally antisymmetric
Levi-Civita symbol
\\

Hodge dual/star
&
$\displaystyle
(\star A_p)_{l_1\cdots l_{n-p}}
\equiv
\frac{\sqrt{|g|}}{p!}\,
\epsilon_{l_1\cdots l_{n-p}k_1\cdots k_p}
A^{k_1\cdots k_p},
\qquad
g\equiv\det(g_{kl})$ \newline with indices raised by the corresponding inverse metric
\\

Hodge-dual/star metrics
&
$\h\star$ denotes the Hodge dual defined using the 4D metric
$\h g_{\mu\nu}$, while $\t\star$ denotes the Hodge dual defined
using the 6D metric $\t g_{mn}$
\\

Dot product
&
$\displaystyle
A_p\cdot B_p
\equiv
\frac{1}{p!}
A_{k_1\cdots k_p}B^{k_1\cdots k_p}$ \newline with indices raised by the corresponding inverse metric
\\

Dot-product metric
&
Indices in dot products are raised with $\h g^{\mu\nu}$ for 4D forms and
with $\t g^{mn}$ for 6D forms in the main text, and with $g^{MN}$ for 10D forms in appendix~\ref{app:SUGRAEOMs}
\\

(Anti)symmetrization
&
$\displaystyle
T_{(N_1\cdots N_p)}
\equiv \frac{1}{p!}\sum_{\sigma\in S_p}
T_{N_{\sigma(1)}\cdots N_{\sigma(p)}},
\quad
T_{[N_1\cdots N_p]}
\equiv \frac{1}{p!}\sum_{\sigma\in S_p}
{\rm sgn}(\sigma)\,
T_{N_{\sigma(1)}\cdots N_{\sigma(p)}}$
\\

Dirac delta
&
$\delta^{(n)}(w-w')$ denotes the coordinate Dirac delta distribution, while
$\displaystyle \delta^{(n)}(w-w')/\sqrt{|g(w)|}$
denotes the corresponding scalar delta distribution
\\

\hline
\caption{Notation and conventions used throughout the paper.}
\label{tab:Conven}\\
\end{longtable}
\endgroup

\section{Type IIB supergravity EOMs}
\label{app:SUGRAEOMs}

In this appendix, we collect the bosonic sector of type IIB supergravity in the 10D Einstein frame, together with the Bianchi identities and equations of motion. The NS--NS fields are $g_{MN}$, $B_{MN}$, and $\Phi$, denoting the metric, the Kalb--Ramond field, and the dilaton, respectively, while the R--R form fields are $C_0$, $C_{MN}$, and $C_{MNPQ}$. For details, see \cite{Polchinski:1998rr,Johnson:2000ch}.
\begin{align}
  \textrm{\it\color{NavyBlue} Action:}\quad S_{\textrm{IIB}}=&\frac1{2\kappa_{10}^2} \bigg[ \int d^{10}X \sqrt{-g}\ R_g+\frac12\int d\Phi\wedge\star d\Phi + \frac12\int e^{-\Phi} H_3\wedge \star H_3 \nn\\
  &+\frac1{2}\int e^{2\Phi} F_1\wedge \star F_1 +\frac12\int e^{\Phi} \tilde{F}_3\wedge \star \tilde{F}_3+ \frac{1}4\int \tilde{F}_5\wedge \star \tilde{F}_5\bigg] \nn\\
  &+\frac{1}{4\kappa_{10}^2}\int C_4\wedge H_3\wedge F_3\,,\quad
  2\kappa_{10}^2=(2\pi)^7{\alpha^\prime}^{4}\,. \label{eq:10DIIBSUGRAAction}
\end{align}
\begin{align}
  \textrm{\it\color{NavyBlue} Field strengths:}\quad &H_3=dB_2\,,\quad F_1=dC_0\,,\quad F_3=dC_2\,,\quad F_5=dC_4\,,\quad \tilde{F}_3=F_3-C_0 H_3\,, \nn\\
  &\tilde{F}_5=F_5-\frac12 C_2\wedge H_3+\frac12 B_2\wedge F_3\,.
\end{align}
\begin{align}
  \textrm{\it\color{NavyBlue} Axiodilaton and 3-form flux}:\quad \tau\equiv C_0+i e^{-\Phi}\,,\quad G_3\equiv F_3-\tau H_3=\tilde{F}_3-i e^{-\Phi}H_3\,.
\end{align}
\begin{align}
  \textrm{\it\color{NavyBlue} Bianchi identities:}\quad d\tilde{F}_5=\frac i2 \frac{G_3\wedge\bar{G}_3}{\textrm{Im}\tau}\,,\quad dG_3=d\tau\wedge\frac{G_3-\bar{G}_3}{2i\textrm{Im}\tau}\,. \label{eq:SUGRABianchi}
\end{align}
\begin{align}
  \textrm{\it\color{NavyBlue} EOMs for form fields:}\quad &d\star G_3=-i \frac{d\tau\wedge\star \textrm{Re}G_3}{\textrm{Im}\tau}+i\tilde{F}_5\wedge G_3\,, \nn\\
  &d\star d\tau=-i\frac{d\tau\wedge\star d\tau}{\textrm{Im}\tau} -\frac{i}2 G_3\wedge\star G_3\,. \label{eq:SUGRAEOMForms}
\end{align}
\begin{align}
   \textrm{\it\color{NavyBlue} Self-duality:}\quad \star\tilde{F}_5=\tilde{F}_5\,.
\end{align}
\begin{align}
  &\textrm{\it\color{NavyBlue} Einstein field equations:}\quad G_{MN}=T^1_{MN}+T^3_{MN}+T^5_{MN}\,,\quad G_{MN}\equiv R_{MN}-\frac12 g_{MN} R_g\,, \nn\\
  &\quad\quad\quad T^1_{MN}\equiv \frac1{2(\textrm{Im}\tau)^2}\partial_{(M}\tau\partial_{N)}\bar{\tau}-\frac1{4(\textrm{Im}\tau)^2} g_{MN}\ d\tau\cdot d\bar{\tau}\,,\nn\\
  &\quad\quad\quad T^3_{MN}\equiv \frac1{2\cdot 2!\textrm{Im}\tau} G{}_{(M}{}^{PQ} \bar{G}{}_{N)PQ} - \frac1{4\textrm{Im}\tau} g_{MN} G_3\cdot\bar{G}_3\,, \nn\\
  &\quad\quad\quad T^5_{MN}\equiv \frac{1}{4\cdot 4!} \tilde{F}{}_{MPQRS} \tilde{F}{{}_N}^{PQRS} -\frac{1}{8} g_{MN} \tilde{F}_5\cdot\tilde{F}_5=\frac{1}{4\cdot 4!} \tilde{F}{}_{MPQRS} \tilde{F}{{}_N}^{PQRS}\,. \label{eq:SUGRAEinsteinEq}
\end{align}
The 10D self-duality constraint on $\tilde F_5$ must be imposed when solving the equations of motion, as it arises from string theory and is also required for closure of the 10D supersymmetry algebra \cite{Schwarz:1983qr}. This constraint has been used in the equations above. In particular, the equation of motion for the $C_4$ potential reduces to the Bianchi identity for $\tilde F_5$ and is therefore not shown separately. In this appendix, the Hodge stars and the dot products use the 10D metric $g_{MN}$ and its inverse $g^{MN}$, respectively; see appendix~\ref{app:Conven}.

\section{D3/O3 local sources and contributions to EOMs}
\label{app:D3O3Loc}

In this appendix, we obtain the contribution of an individual D3-brane/O3-plane to the Bianchi identities and equations of motion following \cite{Giddings:2001yu,Polchinski:1998rr}. The D3-brane/O3-plane worldvolume action in 10D Einstein-frame is given by:
\begin{align}
  &S_{\textrm{loc}}=\underbrace{-T_3\int_{\Sigma_{4}}d^{4}\xi\, \sqrt{|\gamma(\xi)|}}_{\textrm{Dirac-Nambu-Goto}}\ \underbrace{+Q_3\int_{\Sigma_{4}}P[C]_{4}}_{\textrm{Wess-Zumino}}\,, \\
  &\gamma(\xi)\equiv\det \gamma_{\mathfrak{a}\mathfrak{b}}\,,\quad \gamma_{\mathfrak{a}\mathfrak{b}}(\xi)\equiv P[g]_{\mathfrak{a}\mathfrak{b}}=g_{MN}(X_{\rm br}(\xi))\frac{\partial X_{\rm br}^M}{\partial \xi^{\mathfrak{a}}}\frac{\partial X_{\rm br}^N}{\partial \xi^{\mathfrak{b}}}\,, \nn \\
  &P[C]_{\mathfrak{a}_1\cdots\mathfrak{a}_{4}}=C_{M_1\cdots M_{4}}(X_{\rm br}(\xi)) \frac{\partial X_{\rm br}^{M_1}}{\partial \xi^{[\mathfrak{a}_1}}\cdots\frac{\partial X_{\rm br}^{M_{4}}}{\partial \xi^{\mathfrak{a}_{4}]}}\,, \nn\\
  &T_3=
  \begin{cases}
  +\mu_3\,, & \textrm{for D$3$-brane} \\
  -\mu_3/4\,, & \textrm{for O3-plane}
  \end{cases}\,,\quad Q_3=
  \begin{cases}
  +\mu_3\,, & \textrm{for D3-brane} \\
  -\mu_3/4\,, & \textrm{for O3-plane}
  \end{cases}\,,\quad
  \mu_3=(2\pi)^{-3}{\alpha^\prime}^{-2}\,. \label{eq:D3O3charges}
\end{align}
In the above, $X_{\rm br}^M(\xi)$ denote the 10D target space coordinates of the brane spanning a subspace $\Sigma_4$.

The contribution to the 10D  energy-momentum tensor can be obtained by varying the brane action w.r.t. $g^{MN}$ \cite{Cownden:2016hpf}. Only the Dirac-Nambu-Goto term contributes, given by
\begin{align}
  T^{\textrm{loc}}_{MN}(X)= -T_3\kappa_{10}^2 g_{MP}(X)g_{NQ}(X)\int_{\Sigma_{4}}d^{4}\xi\sqrt{|\gamma(\xi)|}\, \gamma^{\mathfrak{a}\mathfrak{b}}(\xi)\frac{\partial X_{\rm br}^P}{\partial \xi^{\mathfrak{a}}}\frac{\partial X_{\rm br}^Q}{\partial \xi^{\mathfrak{b}}}\ \frac{\delta^{10}(X^A-X_{\rm br}^A(\xi))}{\sqrt{-g(X)}}\,.
\end{align}

The Wess-Zumino term can be written as a 10D integral \cite{Cariglia:2004ez,Cownden:2016hpf,Frey:2019fqz}, as follows:
\begin{align}
  &S_{WZ}=\frac{1}{2\kappa_{10}^2}\int C_{4}\wedge \star J_{4}\,, \nn\\
  &J^{M_1\cdots M_{4}}(X)= 2Q_3\kappa_{10}^2 \int_{\Sigma_{4}}d^{4}\xi\ \epsilon^{\mathfrak{a}_1\cdots\mathfrak{a}_{4}} \frac{\delta^{10}(X^N-X_{\rm br}^N(\xi))}{\sqrt{-g(X)}} \frac{\partial X_{\rm br}^{M_1}}{\partial \xi^{\mathfrak{a}_1}}\cdots\frac{\partial X_{\rm br}^{M_{4}}}{\partial \xi^{\mathfrak{a}_{4}}}\,.
\end{align}
Note that $J_4$ as defined above depends on the 10D metric, however $\star J_4$ is metric independent. Due to the self-duality of $\t F_5$, the standard prescription is to include one-half of the physical Wess-Zumino coupling when incorporating the local source into the covariant type IIB pseudo-action \cite{Giddings:2001yu}. Therefore, variation w.r.t. $C_4$ adds a contribution $\star J_4$ (instead of $2\star J_4$) to the corresponding equation of motion. Accordingly, by self-duality of $\t F_5$, the Bianchi identity also acquires the local source $\star J_4$. Thus, in the presence of the brane, $F_5$ cannot be written globally as $dC_4$ with a smooth, globally defined $C_4$.

Incorporating the above modifications, the full set of flux and axiodilaton equations becomes:
\begin{align}
  &d\tilde{F}_5=\frac i2 \frac{G_3\wedge\bar{G}_3}{\textrm{Im}\tau}+\sum_r\star J_4^r\,,\quad dG_3=d\tau\wedge\frac{G_3-\bar{G}_3}{2i\textrm{Im}\tau}\,, \nn\\
  &d\star G_3=-i \frac{d\tau\wedge\star \textrm{Re}G_3}{\textrm{Im}\tau}+i\tilde{F}_5\wedge G_3\,,\quad d\star d\tau=-i\frac{d\tau\wedge\star d\tau}{\textrm{Im}\tau} -\frac{i}2 G_3\wedge\star G_3\,, \label{eq:FluxTauLocal}
\end{align}
while the Einstein field equations become:
\begin{align}
  G_{MN}=T^1_{MN}+T^3_{MN}+T^5_{MN}+\sum_r T^{\textrm{loc},r}_{MN}\,, \label{eq:EinsteinFieldLocal}
\end{align}
where $r$ labels the local sources, generalizing the single-brane discussion above. Since D3/O3 sources do not couple to the axiodilaton in the 10D Einstein frame, the axiodilaton equation of motion receives no local source contribution.

\subsection{Specialization to spacefilling branes}
\label{app:D3O3LocSpacefill}

Now consider a spacefilling D3-brane/O3-plane in Cartesian coordinates, i.e. $\mathfrak{a},\mathfrak{b}$, etc run over $0,1,2,3$ same as $\mu,\nu$, etc. Moreover, choose the brane embedding
\begin{align}
  X_{\rm br}^\mu(\xi)=\xi^\mu\,,\quad X_{\rm br}^m(\xi)=y^m_{\rm br}\,,
\end{align}
where $(y^m_{\rm br})$ are the coordinates of a fixed point $y_{\rm br}$ on the internal manifold. The worldvolume time coordinate $\xi^0$ is aligned with $X_{\rm br}^0$, as in static gauge.

Then, the worldvolume metric and its inverse are:
\begin{align}
  \gamma_{\mu\nu}(\xi)=g_{\mu\nu}(\xi^\mu,y^m_{\rm br})\,,\quad \gamma(\xi)=\det g_{\mu\nu}(\xi^\mu,y^m_{\rm br})\,,\quad \gamma^{\mu\nu}(\xi)=\bar g^{\mu\nu}(\xi^\mu,y^m_{\rm br})\,,
\end{align}
where $\bar g^{\mu\nu}$ denotes the inverse of $g_{\mu\nu}$, the $\mu\nu$-block of the 10D target space metric. Note that, in general $\bar g^{\mu\nu}\neq g^{\mu\nu}$, when mixed components $g_{\mu m}$ are present in $g_{MN}$.

In the above case, we have:
\begin{align}
  &T^{\textrm{loc}}_{MN}(x,y)=-T_3\kappa_{10}^2 g_{M\mu}(x,y)g_{N\nu}(x,y) \bar g^{\mu\nu}(x,y) \frac{\sqrt{-\det g_{\alpha\beta}(x,y)}}{\sqrt{-g(x,y)}} \delta^{6}(y^m-y^m_{\rm br})\,, \nn\\
  &J^{\mu_1\cdots\mu_{4}}(x,y)= 4Q_3\kappa_{10}^2\ \frac{\epsilon^{\mu_1\cdots\mu_{4}}}{\sqrt{-g(X)}} \delta^{6}(y^m-y^m_{\rm br})\,,
\end{align}
while all other components of $J_4$ vanish since $\frac{\partial X_{\rm br}^m}{\partial\xi^\mu}=0$.

In particular, when the 10D metric is a warped geometry as given in \eqref{eq:10Dwarpedgeo}, the nontrivial components become:
\begin{align}
  &T^{\textrm{loc}}_{\rho\sigma}(x,y)=-T_3\kappa_{10}^2 e^{8A(y)} \h g_{\rho\sigma}(x,y) \frac{ \delta^{6}(y^m-y^m_{\rm br})}{\sqrt{\t g(y)}}\,, \nn\\
  &J^{\mu_1\cdots\mu_{4}}(x,y)=-4Q_3\kappa_{10}^2\ e^{2A(y)}\h\epsilon^{\h\mu_1\cdots\h\mu_{4}} \frac{\delta^{6}(y^m-y^m_{\rm br})}{\sqrt{\t g(y)}}\,. \label{eq:WarpedLocalNonTriv}
\end{align}
The above expressions are tensorial, hence also hold in lightcone coordinates.

\section{\texorpdfstring{D$p$}{Dp}-brane gauge fields and contributions to EOMs}
\label{app:DpGaugeField}

In this appendix, we consider a gauge field residing on the worldvolume of a D$p$-brane and obtain its contribution to the equations of motion. The Dirac-Born-Infeld worldvolume action for a D$p$-brane in the 10D Einstein frame is given by \cite{Polchinski:1998rr,Johnson:2000ch,Frey:2003tf}:\footnote{In the presence of a nontrivial worldvolume gauge field, the brane action is referred to as the DBI action rather than the DNG action; cf. appendix~\ref{app:D3O3Loc}.}
\begin{align}
  S_{\textrm{DBI}}&=-T_p\int_{\Sigma_{p+1}}d^{p+1}\xi\, e^{\frac{p-3}{4}\Phi(X_{\rm br}(\xi))}\sqrt{-\det\left[\gamma_{\mathfrak{a}\mathfrak{b}}(\xi) +e^{-\frac{1}{2}\Phi(X_{\rm br}(\xi))}\mathcal{F}_{\mathfrak{a}\mathfrak{b}}(\xi)\right]} \nn\\
  &\supset -T_p\int_{\Sigma_{p+1}} d^{p+1}\xi\, \sqrt{|\gamma(\xi)|}\, e^{\frac{p-7}{4}\Phi(X_{\rm br}(\xi))}\, \frac{1}{4}\mathcal F^{\mathfrak{a}\mathfrak{b}} \mathcal F_{\mathfrak{a}\mathfrak{b}}\,, \nn\\
  &\mathcal F_2=2\pi\alpha^\prime F_2- P[B]_2\,,\quad T_p=(2\pi)^{-p}{\alpha^\prime}^{-\frac{p+1}{2}}\,,
\end{align}
where $\gamma_{\mathfrak{a}\mathfrak{b}}=P[g]_{\mathfrak{a}\mathfrak{b}}$ and $P[B]_2$ are the pullbacks of the 10D metric and the Kalb-Ramond two-form to the brane worldvolume, respectively. $A_1(\xi)$ is the intrinsic worldvolume gauge field, with field strength $F_2=dA_1$, while $P[B]_2$ depends on the worldvolume coordinates through the embedding $X_{\rm br}^M(\xi)$. In the second line, only terms quadratic in the worldvolume gauge field are retained, which will be considered in what follows.

The contribution of the worldvolume gauge field to the 10D energy-momentum tensor can be obtained by varying the quadratic term in the DBI action w.r.t. $g^{MN}$, given by:
\begin{align}
  T^{\mathcal F}_{MN}(X)={}&T_p\kappa_{10}^2
  e^{\frac{p-7}{4}\Phi(X)} g_{MP}(X)g_{NQ}(X)\int_{\Sigma_{p+1}}d^{p+1}\xi\,\sqrt{|\gamma(\xi)|}
  \nn\\
  &\times\left[
  \mathcal F^{\mathfrak a}{}_{\mathfrak c}\mathcal F^{\mathfrak b\mathfrak c}
  -\frac14\gamma^{\mathfrak a\mathfrak b}
  \mathcal F^{\mathfrak c\mathfrak d}\mathcal F_{\mathfrak c\mathfrak d}
  \right]
  \frac{\partial X_{\rm br}^P}{\partial \xi^{\mathfrak a}}
  \frac{\partial X_{\rm br}^Q}{\partial \xi^{\mathfrak b}}\,
  \frac{\delta^{10}(X^A-X_{\rm br}^A(\xi))}{\sqrt{-g(X)}}\,.
\end{align}
The equation of motion and Bianchi identity for the worldvolume gauge field are, respectively:
\begin{align}
  d_{\Sigma_{p+1}}\left(e^{\frac{p-7}{4}\Phi(X_{\rm br}(\xi))}\star_\gamma\mathcal F_2\right)=0\,,\quad d_{\Sigma_{p+1}}\mathcal F_2=-P[H]_3\,.
\end{align}

For $p\neq7$, the dilaton equation of motion receives a contribution containing the factor $\mathcal F^{\mathfrak{a}\mathfrak{b}}\mathcal F_{\mathfrak{a}\mathfrak{b}}$. In addition, the $B_2$ equation of motion acquires a current linear in $\mathcal F_2$.

\subsection{Specialization to spacefilling D3-branes}
\label{app:D3GaugeFieldSpacefill}

Now consider a spacefilling D3-brane, and choose the brane embedding as given in appendix \ref{app:D3O3LocSpacefill}. Moreover, we consider the 10D metric to be a warped geometry as given in \eqref{eq:10Dwarpedgeo}. In this case, the nontrivial components of $T_{MN}^{\mathcal F}$ become:
\begin{align}
  T^{\mathcal F}_{\mu\nu}(x,y)=T_3\kappa_{10}^2e^{4A(y)}e^{-\Phi(x,y)}\left[\mathcal F_{\mu}{}^{\h \rho}\mathcal F_{\nu\rho}-\frac{1}{4}\h g_{\mu\nu}\mathcal F_{\rho\sigma}\mathcal F^{\h\rho\h\sigma}\right]\frac{\delta^6(y^m-y^m_{\rm br})}{\sqrt{\t g(y)}}\,. \label{eq:D3GaugeFieldSpacefillEMTen}
\end{align}
Here, $\mathcal F_2=\mathcal F_2(x,y)$ through both $F_2(x)$ and $P[B]_2(x,y)$, with the $y$-dependence arising solely from the latter. The dependence $F_2=F_2(x)$ follows from the embedding $X_{\rm br}^\mu(\xi)=\xi^\mu$, together with the Dirac delta function which identifies $X_{\rm br}^\mu$ with $x^\mu$.

And, the equation of motion and the Bianchi identity for $\mathcal F_2$ read:
\begin{align}
  \h d\left[e^{-\Phi(x,y_{\rm br})}\h\star\mathcal F_2(x,y_{\rm br})\right]=0\,,\quad \h d\mathcal F_2(x,y_{\rm br})=-P[H]_3(x,y_{\rm br})\,. \label{eq:D3GaugeFieldSpacefillEOM}
\end{align}

Note that, for the spacefilling D3-brane with the above embedding, $P[B]_2$ and $P[H]_3$ survive only if $B_2$ and $H_3$, respectively, have components with no internal leg.


\bibliography{biblio}

\providecommand{\href}[2]{#2}\begingroup\raggedright\begin{thebibliography}{10}

\bibitem{Dasgupta:1999ss}
K.~Dasgupta, G.~Rajesh and S.~Sethi, \emph{{M theory, orientifolds and G - flux}}, \href{https://doi.org/10.1088/1126-6708/1999/08/023}{\emph{JHEP} {\bfseries 08} (1999) 023} [\href{https://arxiv.org/abs/hep-th/9908088}{{\ttfamily hep-th/9908088}}].

\bibitem{Greene:2000gh}
B.R.~Greene, K.~Schalm and G.~Shiu, \emph{{Warped compactifications in M and F theory}}, \href{https://doi.org/10.1016/S0550-3213(00)00400-4}{\emph{Nucl. Phys. B} {\bfseries 584} (2000) 480} [\href{https://arxiv.org/abs/hep-th/0004103}{{\ttfamily hep-th/0004103}}].

\bibitem{Giddings:2001yu}
S.B.~Giddings, S.~Kachru and J.~Polchinski, \emph{{Hierarchies from fluxes in string compactifications}}, \href{https://doi.org/10.1103/PhysRevD.66.106006}{\emph{Phys. Rev. D} {\bfseries 66} (2002) 106006} [\href{https://arxiv.org/abs/hep-th/0105097}{{\ttfamily hep-th/0105097}}].

\bibitem{Cicoli:2023opf}
M.~Cicoli, J.P.~Conlon, A.~Maharana, S.~Parameswaran, F.~Quevedo and I.~Zavala, \emph{{String cosmology: From the early universe to today}}, \href{https://doi.org/10.1016/j.physrep.2024.01.002}{\emph{Phys. Rept.} {\bfseries 1059} (2024) 1} [\href{https://arxiv.org/abs/2303.04819}{{\ttfamily 2303.04819}}].

\bibitem{Marchesano:2024gul}
F.~Marchesano, G.~Shiu and T.~Weigand, \emph{{The Standard Model from String Theory: What Have We Learned?}}, \href{https://doi.org/10.1146/annurev-nucl-102622-012235}{\emph{Ann. Rev. Nucl. Part. Sci.} {\bfseries 74} (2024) 113} [\href{https://arxiv.org/abs/2401.01939}{{\ttfamily 2401.01939}}].

\bibitem{Becker:1996gj}
K.~Becker and M.~Becker, \emph{{M theory on eight manifolds}}, \href{https://doi.org/10.1016/0550-3213(96)00367-7}{\emph{Nucl. Phys. B} {\bfseries 477} (1996) 155} [\href{https://arxiv.org/abs/hep-th/9605053}{{\ttfamily hep-th/9605053}}].

\bibitem{Becker:2001pm}
K.~Becker and M.~Becker, \emph{{Supersymmetry breaking, M theory and fluxes}}, \href{https://doi.org/10.1088/1126-6708/2001/07/038}{\emph{JHEP} {\bfseries 07} (2001) 038} [\href{https://arxiv.org/abs/hep-th/0107044}{{\ttfamily hep-th/0107044}}].

\bibitem{Chowdhury:2019kaq}
S.D.~Chowdhury, A.~Gadde, T.~Gopalka, I.~Halder, L.~Janagal and S.~Minwalla, \emph{{Classifying and constraining local four photon and four graviton S-matrices}}, \href{https://doi.org/10.1007/JHEP02(2020)114}{\emph{JHEP} {\bfseries 02} (2020) 114} [\href{https://arxiv.org/abs/1910.14392}{{\ttfamily 1910.14392}}].

\bibitem{Chandorkar:2021viw}
D.~Chandorkar, S.D.~Chowdhury, S.~Kundu and S.~Minwalla, \emph{{Bounds on Regge growth of flat space scattering from bounds on chaos}}, \href{https://doi.org/10.1007/JHEP05(2021)143}{\emph{JHEP} {\bfseries 05} (2021) 143} [\href{https://arxiv.org/abs/2102.03122}{{\ttfamily 2102.03122}}].

\bibitem{Strings2024:OpenQuestions}
H.~Ooguri and A.~Strominger, ``{The Future of String Theory: 100 Open Questions}.'' Strings 2024, CERN, Geneva, questions 44 and 45, \url{https://indico.cern.ch/event/1284995/contributions/5976316/}, 2024.

\bibitem{Strings2026:ConcludingRemarks}
H.~Ooguri, ``{Concluding Remarks}.'' Strings 2026, Shanghai, question 20, \url{https://ooguri.caltech.edu/documents/34915/Ooguri_Strings_2026_Concluding_Remarks.pdf}, 2026.

\bibitem{Aichelburg:1970dh}
P.C.~Aichelburg and R.U.~Sexl, \emph{{On the Gravitational field of a massless particle}}, \href{https://doi.org/10.1007/BF00758149}{\emph{Gen. Rel. Grav.} {\bfseries 2} (1971) 303}.

\bibitem{Dray:1984ha}
T.~Dray and G.~'t~Hooft, \emph{{The Gravitational Shock Wave of a Massless Particle}}, \href{https://doi.org/10.1016/0550-3213(85)90525-5}{\emph{Nucl. Phys. B} {\bfseries 253} (1985) 173}.

\bibitem{Sfetsos:1994xa}
K.~Sfetsos, \emph{{On gravitational shock waves in curved space-times}}, \href{https://doi.org/10.1016/0550-3213(94)00573-W}{\emph{Nucl. Phys. B} {\bfseries 436} (1995) 721} [\href{https://arxiv.org/abs/hep-th/9408169}{{\ttfamily hep-th/9408169}}].

\bibitem{Emparan:2001ce}
R.~Emparan, \emph{{Exact gravitational shock waves and Planckian scattering on branes}}, \href{https://doi.org/10.1103/PhysRevD.64.024025}{\emph{Phys. Rev. D} {\bfseries 64} (2001) 024025} [\href{https://arxiv.org/abs/hep-th/0104009}{{\ttfamily hep-th/0104009}}].

\bibitem{Kaloper:2005wa}
N.~Kaloper, \emph{{Gravitational shock waves and their scattering in brane-induced gravity}}, \href{https://doi.org/10.1103/PhysRevD.71.129905}{\emph{Phys. Rev. D} {\bfseries 71} (2005) 086003} [\href{https://arxiv.org/abs/hep-th/0502035}{{\ttfamily hep-th/0502035}}].

\bibitem{Tolley:2007et}
A.J.~Tolley, C.P.~Burgess, C.~de~Rham and D.~Hoover, \emph{{Exact Wave Solutions to 6D Gauged Chiral Supergravity}}, \href{https://doi.org/10.1088/1126-6708/2008/07/075}{\emph{JHEP} {\bfseries 07} (2008) 075} [\href{https://arxiv.org/abs/0710.3769}{{\ttfamily 0710.3769}}].

\bibitem{tHooft:1987vrq}
G.~'t~Hooft, \emph{{Graviton Dominance in Ultrahigh-Energy Scattering}}, \href{https://doi.org/10.1016/0370-2693(87)90159-6}{\emph{Phys. Lett. B} {\bfseries 198} (1987) 61}.

\bibitem{Kabat:1992tb}
D.N.~Kabat and M.~Ortiz, \emph{{Eikonal quantum gravity and Planckian scattering}}, \href{https://doi.org/10.1016/0550-3213(92)90627-N}{\emph{Nucl. Phys. B} {\bfseries 388} (1992) 570} [\href{https://arxiv.org/abs/hep-th/9203082}{{\ttfamily hep-th/9203082}}].

\bibitem{Camanho:2014apa}
X.O.~Camanho, J.D.~Edelstein, J.~Maldacena and A.~Zhiboedov, \emph{{Causality Constraints on Corrections to the Graviton Three-Point Coupling}}, \href{https://doi.org/10.1007/JHEP02(2016)020}{\emph{JHEP} {\bfseries 02} (2016) 020} [\href{https://arxiv.org/abs/1407.5597}{{\ttfamily 1407.5597}}].

\bibitem{Nastase:2004pc}
H.~Nastase, \emph{{On high energy scattering inside gravitational backgrounds}},  \href{https://arxiv.org/abs/hep-th/0410124}{{\ttfamily hep-th/0410124}}.

\bibitem{KoemansCollado:2019lnh}
A.~Koemans~Collado and S.~Thomas, \emph{{Eikonal Scattering in Kaluza-Klein Gravity}}, \href{https://doi.org/10.1007/JHEP04(2019)171}{\emph{JHEP} {\bfseries 04} (2019) 171} [\href{https://arxiv.org/abs/1901.05869}{{\ttfamily 1901.05869}}].

\bibitem{Blau:2001ne}
M.~Blau, J.M.~Figueroa-O'Farrill, C.~Hull and G.~Papadopoulos, \emph{{A New maximally supersymmetric background of IIB superstring theory}}, \href{https://doi.org/10.1088/1126-6708/2002/01/047}{\emph{JHEP} {\bfseries 01} (2002) 047} [\href{https://arxiv.org/abs/hep-th/0110242}{{\ttfamily hep-th/0110242}}].

\bibitem{Russo:2002rq}
J.G.~Russo and A.A.~Tseytlin, \emph{{On solvable models of type 2B superstring in NS NS and RR plane wave backgrounds}}, \href{https://doi.org/10.1088/1126-6708/2002/04/021}{\emph{JHEP} {\bfseries 04} (2002) 021} [\href{https://arxiv.org/abs/hep-th/0202179}{{\ttfamily hep-th/0202179}}].

\bibitem{Michelson:2002wa}
J.~Michelson, \emph{{Twisted toroidal compactification of pp waves}}, \href{https://doi.org/10.1103/PhysRevD.66.066002}{\emph{Phys. Rev. D} {\bfseries 66} (2002) 066002} [\href{https://arxiv.org/abs/hep-th/0203140}{{\ttfamily hep-th/0203140}}].

\bibitem{Maldacena:2002fy}
J.M.~Maldacena and L.~Maoz, \emph{{Strings on pp waves and massive two-dimensional field theories}}, \href{https://doi.org/10.1088/1126-6708/2002/12/046}{\emph{JHEP} {\bfseries 12} (2002) 046} [\href{https://arxiv.org/abs/hep-th/0207284}{{\ttfamily hep-th/0207284}}].

\bibitem{Russo:2002qj}
J.G.~Russo and A.A.~Tseytlin, \emph{{A Class of exact pp wave string models with interacting light cone gauge actions}}, \href{https://doi.org/10.1088/1126-6708/2002/09/035}{\emph{JHEP} {\bfseries 09} (2002) 035} [\href{https://arxiv.org/abs/hep-th/0208114}{{\ttfamily hep-th/0208114}}].

\bibitem{Sadri:2003ib}
D.~Sadri and M.M.~Sheikh-Jabbari, \emph{{String theory on parallelizable pp waves}}, \href{https://doi.org/10.1088/1126-6708/2003/06/005}{\emph{JHEP} {\bfseries 06} (2003) 005} [\href{https://arxiv.org/abs/hep-th/0304169}{{\ttfamily hep-th/0304169}}].

\bibitem{Shiu:2008ry}
G.~Shiu, G.~Torroba, B.~Underwood and M.R.~Douglas, \emph{{Dynamics of Warped Flux Compactifications}}, \href{https://doi.org/10.1088/1126-6708/2008/06/024}{\emph{JHEP} {\bfseries 06} (2008) 024} [\href{https://arxiv.org/abs/0803.3068}{{\ttfamily 0803.3068}}].

\bibitem{Frey:2006wv}
A.R.~Frey and A.~Maharana, \emph{{Warped spectroscopy: Localization of frozen bulk modes}}, \href{https://doi.org/10.1088/1126-6708/2006/08/021}{\emph{JHEP} {\bfseries 08} (2006) 021} [\href{https://arxiv.org/abs/hep-th/0603233}{{\ttfamily hep-th/0603233}}].

\bibitem{Firouzjahi:2005qs}
H.~Firouzjahi and S.H.H.~Tye, \emph{{The Shape of gravity in a warped deformed conifold}}, \href{https://doi.org/10.1088/1126-6708/2006/01/136}{\emph{JHEP} {\bfseries 01} (2006) 136} [\href{https://arxiv.org/abs/hep-th/0512076}{{\ttfamily hep-th/0512076}}].

\bibitem{Andriot:2019hay}
D.~Andriot and D.~Tsimpis, \emph{{Gravitational waves in warped compactifications}}, \href{https://doi.org/10.1007/JHEP06(2020)100}{\emph{JHEP} {\bfseries 06} (2020) 100} [\href{https://arxiv.org/abs/1911.01444}{{\ttfamily 1911.01444}}].

\bibitem{NORDTVEDT1962426}
K.~Nordtvedt and H.~Pagels, \emph{Electromagnetic plane wave solutions in general relativity}, \href{https://doi.org/https://doi.org/10.1016/0003-4916(62)90039-8}{\emph{Annals of Physics} {\bfseries 17} (1962) 426}.

\bibitem{Myers:1999ps}
R.C.~Myers, \emph{{Dielectric branes}}, \href{https://doi.org/10.1088/1126-6708/1999/12/022}{\emph{JHEP} {\bfseries 12} (1999) 022} [\href{https://arxiv.org/abs/hep-th/9910053}{{\ttfamily hep-th/9910053}}].

\bibitem{Myers:2003bw}
R.C.~Myers, \emph{{NonAbelian phenomena on D branes}}, \href{https://doi.org/10.1088/0264-9381/20/12/302}{\emph{Class. Quant. Grav.} {\bfseries 20} (2003) S347} [\href{https://arxiv.org/abs/hep-th/0303072}{{\ttfamily hep-th/0303072}}].

\bibitem{Johnson:2000ch}
C.V.~Johnson, \emph{{D-brane primer}},  in \emph{{Theoretical Advanced Study Institute in Elementary Particle Physics (TASI 99): Strings, Branes, and Gravity}}, pp.~129--350, 7, 2000, \href{https://doi.org/10.1142/9789812799630_0002}{DOI} [\href{https://arxiv.org/abs/hep-th/0007170}{{\ttfamily hep-th/0007170}}].

\bibitem{Frey:2003tf}
A.R.~Frey, \emph{{Warped strings: Selfdual flux and contemporary compactifications}},  other thesis, 8, 2003, [\href{https://arxiv.org/abs/hep-th/0308156}{{\ttfamily hep-th/0308156}}].

\bibitem{Hebecker:2023qwl}
A.~Hebecker, J.~Jaeckel and R.~Kuespert, \emph{{Small kinetic mixing in string theory}}, \href{https://doi.org/10.1007/JHEP04(2024)116}{\emph{JHEP} {\bfseries 04} (2024) 116} [\href{https://arxiv.org/abs/2311.10817}{{\ttfamily 2311.10817}}].

\bibitem{Lousto:1988ua}
C.O.~Lousto and N.G.~Sanchez, \emph{{The Curved Shock Wave Space-time of Ultrarelativistic Charged Particles and Their Scattering}}, \href{https://doi.org/10.1142/S0217751X9000043X}{\emph{Int. J. Mod. Phys. A} {\bfseries 5} (1990) 915}.

\bibitem{Steinbauer:1996fv}
R.~Steinbauer, \emph{{The Ultrarelativistic Reissner-Nordstrom field in the Colombeau algebra}}, \href{https://doi.org/10.1063/1.531819}{\emph{J. Math. Phys.} {\bfseries 38} (1997) 1614} [\href{https://arxiv.org/abs/gr-qc/9606059}{{\ttfamily gr-qc/9606059}}].

\bibitem{Steinbauer:2006qi}
R.~Steinbauer and J.A.~Vickers, \emph{{The Use of generalised functions and distributions in general relativity}}, \href{https://doi.org/10.1088/0264-9381/23/10/R01}{\emph{Class. Quant. Grav.} {\bfseries 23} (2006) R91} [\href{https://arxiv.org/abs/gr-qc/0603078}{{\ttfamily gr-qc/0603078}}].

\bibitem{Frey:2025rvf}
A.R.~Frey and R.~Mahanta, \emph{{Dimensional reduction and K{\"a}hler metric for metric moduli in imaginary self-dual flux}}, \href{https://doi.org/10.1007/JHEP07(2025)248}{\emph{JHEP} {\bfseries 07} (2025) 248} [\href{https://arxiv.org/abs/2501.08623}{{\ttfamily 2501.08623}}].

\bibitem{Frey:2008xw}
A.R.~Frey, G.~Torroba, B.~Underwood and M.R.~Douglas, \emph{{The Universal Kahler Modulus in Warped Compactifications}}, \href{https://doi.org/10.1088/1126-6708/2009/01/036}{\emph{JHEP} {\bfseries 01} (2009) 036} [\href{https://arxiv.org/abs/0810.5768}{{\ttfamily 0810.5768}}].

\bibitem{Frey:2013bha}
A.R.~Frey and J.~Roberts, \emph{{The Dimensional Reduction and K{\"a}hler Metric of Forms In Flux and Warping}}, \href{https://doi.org/10.1007/JHEP10(2013)021}{\emph{JHEP} {\bfseries 10} (2013) 021} [\href{https://arxiv.org/abs/1308.0323}{{\ttfamily 1308.0323}}].

\bibitem{Edelstein:2021jyu}
J.D.~Edelstein, R.~Ghosh, A.~Laddha and S.~Sarkar, \emph{{Causality constraints in Quadratic Gravity}}, \href{https://doi.org/10.1007/JHEP09(2021)150}{\emph{JHEP} {\bfseries 09} (2021) 150} [\href{https://arxiv.org/abs/2107.07424}{{\ttfamily 2107.07424}}].

\bibitem{Cicoli:2022vny}
M.~Cicoli, M.~Licheri, R.~Mahanta and A.~Maharana, \emph{{Flux vacua with approximate flat directions}}, \href{https://doi.org/10.1007/JHEP10(2022)086}{\emph{JHEP} {\bfseries 10} (2022) 086} [\href{https://arxiv.org/abs/2209.02720}{{\ttfamily 2209.02720}}].

\bibitem{SekharChivukula:2019yul}
R.~Sekhar~Chivukula, D.~Foren, K.A.~Mohan, D.~Sengupta and E.H.~Simmons, \emph{{Scattering amplitudes of massive spin-2 Kaluza-Klein states grow only as ${\cal O}(s)$}}, \href{https://doi.org/10.1103/PhysRevD.101.055013}{\emph{Phys. Rev. D} {\bfseries 101} (2020) 055013} [\href{https://arxiv.org/abs/1906.11098}{{\ttfamily 1906.11098}}].

\bibitem{SekharChivukula:2019qih}
R.~Sekhar~Chivukula, D.~Foren, K.A.~Mohan, D.~Sengupta and E.H.~Simmons, \emph{{Sum Rules for Massive Spin-2 Kaluza-Klein Elastic Scattering Amplitudes}}, \href{https://doi.org/10.1103/PhysRevD.100.115033}{\emph{Phys. Rev. D} {\bfseries 100} (2019) 115033} [\href{https://arxiv.org/abs/1910.06159}{{\ttfamily 1910.06159}}].

\bibitem{Chivukula:2022tla}
R.S.~Chivukula, D.~Foren, K.A.~Mohan, D.~Sengupta and E.H.~Simmons, \emph{{Spin-2 Kaluza-Klein scattering in a stabilized warped background}}, \href{https://doi.org/10.1103/PhysRevD.107.035015}{\emph{Phys. Rev. D} {\bfseries 107} (2023) 035015} [\href{https://arxiv.org/abs/2206.10628}{{\ttfamily 2206.10628}}].

\bibitem{Bonifacio:2019ioc}
J.~Bonifacio and K.~Hinterbichler, \emph{{Unitarization from Geometry}}, \href{https://doi.org/10.1007/JHEP12(2019)165}{\emph{JHEP} {\bfseries 12} (2019) 165} [\href{https://arxiv.org/abs/1910.04767}{{\ttfamily 1910.04767}}].

\bibitem{Quirant:2024ian}
J.~Quirant, \emph{{Dimensionally reducing the classical Regge growth conjecture}}, \href{https://doi.org/10.1103/PhysRevD.110.066003}{\emph{Phys. Rev. D} {\bfseries 110} (2024) 066003} [\href{https://arxiv.org/abs/2405.10100}{{\ttfamily 2405.10100}}].

\bibitem{Cho:2023mhw}
M.~Cho and M.~Kim, \emph{{A worldsheet description of flux compactifications}}, \href{https://doi.org/10.1007/JHEP05(2024)247}{\emph{JHEP} {\bfseries 05} (2024) 247} [\href{https://arxiv.org/abs/2311.04959}{{\ttfamily 2311.04959}}].

\bibitem{Polchinski:1998rr}
J.~Polchinski, \emph{{String theory. Vol. 2: Superstring theory and beyond}}, Cambridge Monographs on Mathematical Physics, Cambridge University Press (12, 2007), \href{https://doi.org/10.1017/CBO9780511618123}{10.1017/CBO9780511618123}.

\bibitem{Schwarz:1983qr}
J.H.~Schwarz, \emph{{Covariant Field Equations of Chiral N=2 D=10 Supergravity}}, \href{https://doi.org/10.1016/0550-3213(83)90192-X}{\emph{Nucl. Phys. B} {\bfseries 226} (1983) 269}.

\bibitem{Cownden:2016hpf}
B.~Cownden, A.R.~Frey, M.C.D.~Marsh and B.~Underwood, \emph{{Dimensional Reduction for D3-brane Moduli}}, \href{https://doi.org/10.1007/JHEP12(2016)139}{\emph{JHEP} {\bfseries 12} (2016) 139} [\href{https://arxiv.org/abs/1609.05904}{{\ttfamily 1609.05904}}].

\bibitem{Cariglia:2004ez}
M.~Cariglia and K.~Lechner, \emph{{Intersecting D-branes, Chern-kernels and the inflow mechanism}}, \href{https://doi.org/10.1016/j.nuclphysb.2004.08.023}{\emph{Nucl. Phys. B} {\bfseries 700} (2004) 157} [\href{https://arxiv.org/abs/hep-th/0406083}{{\ttfamily hep-th/0406083}}].

\bibitem{Frey:2019fqz}
A.R.~Frey, \emph{{Dirac branes for Dirichlet branes: Supergravity actions}}, \href{https://doi.org/10.1103/PhysRevD.102.046017}{\emph{Phys. Rev. D} {\bfseries 102} (2020) 046017} [\href{https://arxiv.org/abs/1907.12755}{{\ttfamily 1907.12755}}].

\end{thebibliography}\endgroup
\bibliographystyle{JHEP}

\end{document}